\documentclass[reprint, pra, superscriptaddress, preprintnumbers, nofootinbib]{revtex4-2}

\usepackage{graphicx}
\usepackage{bm}
\usepackage{amsmath, amssymb}
\usepackage{dsfont}
\usepackage{xcolor}
\usepackage{array}
\usepackage{multirow}
\usepackage{siunitx}
\usepackage{upgreek}
\usepackage[caption=false]{subfig}
\usepackage[colorlinks=true, linkcolor=blue, citecolor=blue, urlcolor=blue]{hyperref}

\newcommand{\numberthis}{\addtocounter{equation}{1}\tag{\theequation}}
\newcommand{\dd}{\mathrm{d}}

\newcolumntype{P}[1]{>{\centering\arraybackslash}p{#1}}

\newcommand{\doubleunderline}[1]{\underline{\underline{#1}}} % notation from Hanns 

\begin{document}

\title{Multi-mode QED for x-ray waveguides with multiple layers of Mössbauer nuclei}

%%%%%%%%%%%%%%%%%%%%%%%%%%%%%%%%%%%%%%%%%%%%%%%%%%%%%%%%%%%%%%%%%%%%%%%%%%%%%%%%%

\author{Julien \surname{Spitzlay}}
\email{}
\affiliation{Julius-Maximilians-Universit{\"a}t W{\"u}rzburg, Institute for Theoretical Physics and Astrophysics, Am Hubland, 97074 W{\"u}rzburg, Germany}
\affiliation{W{\"u}rzburg-Dresden Cluster of Excellence ctd.qmat}

\author{Hanns  \surname{Zimmermann}}
\affiliation{Julius-Maximilians-Universit{\"a}t W{\"u}rzburg, Institute for Theoretical Physics and Astrophysics, Am Hubland, 97074 W{\"u}rzburg, Germany}
\affiliation{W{\"u}rzburg-Dresden Cluster of Excellence ctd.qmat}
\affiliation{Forschungsinstitut Code, Universität der Bundeswehr, Carl-Wery-Str. 18, 81739 München, Germany}

\author{Adriana P\'alffy}
\email{adriana.palffy-buss@uni-wuerzburg.de}
%\affiliation{ Max-Planck-Institut f\"ur Kernphysik, Saupfercheckweg 1, 69117 Heidelberg, Germany}
\affiliation{Julius-Maximilians-Universit{\"a}t W{\"u}rzburg, Institute for Theoretical Physics and Astrophysics, Am Hubland, 97074 W{\"u}rzburg, Germany}
\affiliation{W{\"u}rzburg-Dresden Cluster of Excellence ctd.qmat}

%%%%%%%%%%%%%%%%%%%%%%%%%%%%%%%%%%%%%%%%%%%%%%%%%%%%%%%%%%%%%%%%%%%%%%%%%%%%%%%%%

\date{\today}

\begin{abstract}
A waveguide quantum electrodynamics (QED) framework for x-ray waveguides containing multiple layers of Mössbauer nuclei interacting with several guided modes is developed. While previous theoretical descriptions were restricted to a single resonant layer, our approach captures the mesoscopic quantum dynamics of multi-mode waveguides with multiple spatially separated layers. Based on a Green's function ansatz for the field-nucleus interaction, we investigate several waveguide configurations with up to five resonant layers. We show that the distinct spatial field distributions of the guided modes enable selective coupling to individual layers and importantly allow for the formation of a quantum-optical dark state. These results establish a versatile platform for engineering light-matter interactions in multi-layer x-ray waveguides. Beyond the configurations explored here, this approach opens up the opportunity for investigating topological and non-Hermitian phenomena in x-ray quantum photonics.

\end{abstract}
%%%%%%%%%%%%%%%%%%%%%%%%%%%%%%%%%%%%%%%%%%%%%%%%%%%%%%%%%%%%%%%%%%%%%%%%%%%%%%%%%

\maketitle

\section{Introduction}
\label{intro}
Quantum optics most often investigates how optical, visible light interacts resonantly with matter at the quantum level, for instance driving valence electronic transitions in atoms. Going to higher frequencies up to x rays requires finding  suitable resonant transitions in the matter part \cite{adams2013x}. One solution is offered by stable nuclei with low-lying first excited states, in the range of tens of keV transition energy. When occurring recoillessly in solid-state targets, these  transitions have very narrow widths even at room temperature and are very clean quantum optical systems ~\cite{mossbauer1958kernresonanzfluoreszenz, hannon1999coherent}.
X rays offer several beneficial properties since they are easy to detect~\cite{adams2013x}, can be focused down to nanometer scale \cite{x-focusing} and support fast information processing due to their high frequencies~\cite{kuznetsova2017quantum, Liao2014} with potential applications in photonic circuits~\cite{politi2008silica, liao2014proposed}. Combining these favorable properties of nuclear transitions and high-frequency photons is the basis of x-ray or nuclear quantum optics.

Quantum optical experiments exploiting Mössbauer nuclei can be performed in different target geometries, involving bulk targets  or thin-film multi-layer nanostructures. In normal incidence, x rays propagate resonantly in bulk samples, i.e., thick slabs or foils, interfering constructively in the forward direction and giving rise to Nuclear Forward Scattering (NFS) \cite{vanB1992,hannon1999coherent}. A different approach is to fabricate nanostructured samples by alternating thin-film layers of materials with high and low atomic number $Z$.  Such layered structures can act as lossy x-ray cavities or waveguides \cite{rohlsberger2004nuclear,rohlsberger2021quantum}. 
Thin-film nanostructures with embedded layers of Mössbauer nuclei can be probed in grazing incidence or in so-called front coupling geometry. In grazing-incidence geometry,  x-rays are illuminating from the top into the sample at a very small angle. At certain resonant angles, the x-ray field is coupling to a single guided mode of the nanostructure, which acts as a lossy cavity. Experiments employing thin-film nanostructures with a single embedded layer of Mössbauer nuclei have demonstrated interesting quantum-optical phenomena, for instance single-photon superradiance and the associated collective Lamb shift \cite{rohlsberger2010collective}, spontaneously generated nuclear coherences \cite{Heeg2013Vacuum}, and subluminal propagation of x-ray pulses \cite{Heeg2015}. In nanostructures with two embedded nuclear layers, additional coupling and interference effects between the layers can lead to  electromagnetically induced transparency \cite{rohlsberger2012electromagnetically} or Rabi oscillations between the two nuclear ensembles \cite{haber2017rabi}. 

\begin{figure}[t] 
\centering 
\includegraphics[width=8.2cm]{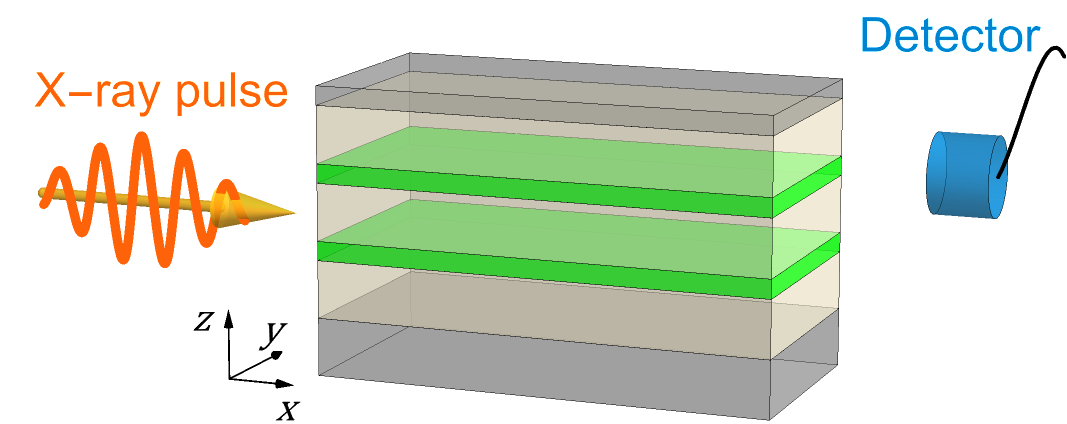} 
\caption{Schematic structure of an x-ray waveguide in front coupling geometry. The x-ray pulse propagates through the two layers of resonant Mössbauer nuclei (marked in green) along the $x$ direction. The cladding material (dark gray) is positioned on the top and bottom while the filling material surrounds the Mössbauer layers.} 
\label{fig:setup}
\end{figure}

X rays can also resonantly propagate along the layered structure in waveguide geometry. Collective nuclear excitation and pulse propagation in single-mode x-ray waveguides were only recently observed experimentally \cite{lohse2025collective}. The excitation and collective dynamics of Mössbauer nuclei coupled in forward incidence to a single-mode nanometer-thin x-ray waveguide were resolved in both time and position for two geometries: (i) resonant beam coupling, where x rays illuminated the nanostructure in grazing incidence, detecting the x-ray propagation at the side of the waveguide, and (ii) front coupling (FC), where illumination and detection are both from the side of the nanostructure waveguide, as illustrated in Fig.~\ref{fig:setup}.

For both resonant beam coupling and FC geometries, the theoretical description has so far treated only the simplest cases. For resonant beam coupling, Ref.~\cite{lohse2025collective} presented an analytical solution for a single-mode waveguide and a single embedded layer of resonant Mössbauer nuclei. For FC, Ref.~\cite{andrejic2024waveguide} treated the case of a single resonant layer interacting with one or two guided modes. However, in practice, interesting quantum optical effects emerge in nanostructures with more than one nuclear layer.  Indeed, increasing the number of resonant layers has successively unlocked richer phenomena: From single-layer superradiance~\cite{rohlsberger2010collective} through two-layer electromagnetically induced transparency~\cite{rohlsberger2012electromagnetically} and collective
Rabi oscillations~\cite{haber2017rabi} to multi-layer realizations of topological models~\cite{Zimmermann2025}. However, so far the required theoretical formalism for more complicated thin-film waveguides is not available.
 We remediate this shortcoming in a series of two back-to-back works which extend the existing formalisms to include both multiple layers of resonant nuclei and multiple waveguide modes. In  a companion work, we have 
 investigated theoretically the nuclear excitation dynamics of multiple layers of Mössbauer nuclei in resonant beam coupling \cite{RBC_us}.
 
In this work, we generalise the theoretical framework for the FC geometry to an arbitrary number $N_L$ of resonant layers placed at different transverse positions within the waveguide, coupling to an arbitrary number $N_\Lambda$ of guided modes. 
To this end, we derive a Volterra integral equation of motion for the magnetic field inside such a waveguide. As a next step we show that the integral equation can be written as a differential equation and can be numerically solved. Furthermore, we simulate key observables accessible in an experiment to elucidate the experimental features of the multi-mode dynamics. The formalism thereby provides a compact and computationally efficient framework for the design of multi-layer waveguide geometries. Eventually, we apply the theory to four key setups hosting up to five layers and three modes. By varying the layer configurations, we study the influence on observable quantities like transmission or time spectra. Moreover, we identify a layer configuration which produces a dark state. The multi-layer, multi-mode formalism developed here paves the way for new investigations in the front-coupling waveguide geometry, where the additional degree of freedom provided by the transverse mode structure offers new ways for tailoring nuclear quantum optical setups towards exploiting topological, non-Hermitian features.

%%%%%%%%%%%%%%%%%%%%%%%%%%%%%%%%%%%%%%%%%%%%%%%%%%%%%%%%%%%%%%%%%%%%%%%%%%%%%%%%%%%%%%%%%%%%%%%%%%%%%%%%%%%%%%%
%%%%%%%%%%%%%%%%%%%%%%%%%%%%%%%%%%%%%%%%%%%%%%%%%%%%%%%%%%%%%%%%%%%%%%%%%%%%%%%%%%%%%%%%%%%%%%%%%%%%%%%%%%%%%%%

This paper is structured as follows. Section~\ref{sec:theory} summarizes the theoretical framework for planar x-ray waveguides based on the dyadic Green's function
formalism and recalls the single-layer result of Ref.~\cite{andrejic2024waveguide} as a reference point. In the next part we present the extension to multilayer setups and show how to solve the equation of motion (Sec.~\ref{sec:multilayer}). Furthermore, we discuss how the internal waveguide dynamics is accessible in an experiment in Sec.~\ref{sec:multilayer_detection}. In Sec.~\ref{sec:waveguide_structures}, we apply the method to several numerical example setups and show that the formalism gives a direct access to the interpretation of the observed features. The paper closes with conclusions and outlook in Sec.~\ref{sec:fin}.

%%%%%%%%%%%%%%%%%%%%%%%%%%%%%%%%%%%%%%%%%%%%%%%%%%%%%%%%%%%%%%%%%%%%%%%%%%%%%%%%%%%%%%%%%%%%%%%%%%%%%%%%%%%%%%%
\section{Theoretical background}
\label{sec:theory}
%%%%%%%%%%%%%%%%%%%%%%%%%%%%%%%%%%%%%%%%%%%%%%%%%%%%%%%%%%%%%%%%%%%%%%%%%%%%%%%%%%%%%%%%%%%%%%%%%%%%%%%%%%%%%%%

In this Section we introduce the theoretical framework of x-ray waveguide QED~\cite{andrejic2024waveguide, lohse2024nano} in a compact form and extend it to the multi-layer, multi-mode nanostructures that form the basis of the present work. 

An example of a layered thin-film waveguide is depicted in Fig.~\ref{fig:setup}. The structure consists of a stack of different materials arranged in  planar geometry. The materials vary in their atomic number $Z$ and are chosen such that the outermost layers have a high-$Z$ number. These cladding layers (depicted in dark gray) deflect x-rays stronger than the guiding or filler material (depicted in light gray) with a low $Z$-number. Such a setup allows for the observation of total external reflection of the x-ray radiation~\cite{spiller1974propagation, bergemann2003focusing}, leading to a confinement of the radiation and a formation of modes. Depending on the geometry, a different number of modes can be hosted inside the waveguide. This structure is the pure waveguide. By embedding another material consisting of Mössbauer nuclei in the guiding layer, one enables resonant light-matter interaction on top of the propagation dynamics inside the waveguide. The layers of resonant material are placed between the low-$Z$ filler material. 

Without loss of generality, in the following we consider the $^{57}$Fe Mössbauer nucleus which has a $14.4 \,  \mathrm{keV}$ magnetic dipole ($M1$) transition between the $I_g = 1/2$ ground state and the $I_e = 3/2$ excited state with a natural linewidth  of $\hbar\gamma = 4.7 \, \mathrm{neV}$~\cite{rohlsberger2004nuclear}. For simplicity, we assume here a two-level nuclear quantum optical system.  Since the transition energy lies well above all electronic resonances, the background waveguide medium responds as a linear dielectric with a refractive index that is essentially frequency-independent across the nuclear bandwidth. The nuclear response can therefore be treated perturbatively on top of the photonic eigenmodes of the bare waveguide~\cite{lohse2024nano}.

Historically, previous theoretical approaches   such as by Hannon and Trammel~\cite{hannonMossbauerDiffractionII1969,hannonMossbauerDiffractionIII1974,hannonMossbauerDiffractionQuantum1968,hannonGrazingincidenceAntireflectionFilms1985a,hannonGrazingincidenceAntireflectionFilms1985}, as well as Sturhahn~\cite{sturhahnNuclearResonantSpectroscopy2004,sturhahnTheoreticalAspectsIncoherent1999} have modelled grazing incidence x-ray reflection on thin films using a diagrammatic expansion for the photonic scattering. The nuclear interaction is treated semi-classically, with the nuclear transitions taken to be linear dipole oscillators. A more recent model, developed by Heeg and Evers~\cite{heegXrayQuantumOptics2013, heegCollectiveEffectsMultiple2015} has focused on the quantum optical perspective, with the emphasis being on the resonant interaction of the nuclei with the cavity mode. A Green's function approach for the scattering part of the Hamiltonian has been developed by Lentrodt \textit{et al.}~\cite{lentrodtInitioQuantumModels2020} and Kong \textit{et al.}~\cite{kongGreenSfunctionFormalism2020}. These works use analytic expressions for the Green's functions in layered media, developed by Toma{\v s}~\cite{tomasGreenFunctionMultilayers1995a} (and later on also by  Johansson \cite{Johansson2011}), which can be expressed in terms of the layer matrix formalism for planar scattering.
Refs.~\cite{lentrodtInitioQuantumModels2020,kongGreenSfunctionFormalism2020} provide a connection between the linear response of the quantum optical model \cite{heegXrayQuantumOptics2013, heegCollectiveEffectsMultiple2015} to the scattering model of Hannon, Trammel, Sturhahn \textit{et al}.  

Going from grazing incidence to FC geometry requires a more advanced degree of complexity due to the more complicated initial condition. Compared to grazing incidence, the broken translational symmetry results in direct driving of a superposition of attenuated guided modes of the waveguide, rather than the grazing incidence picture of a single Fourier mode with conserved wave-vector.  This geometry has been only scarcely investigated so far in the context of resonant nuclear scattering. We are aware of two proposals for embedding M{\"o}ssbauer nuclei in tapered waveguides showing the potential for reaching inversion of the resonant transition~\cite{chenTransientNuclearInversion2022}, or  considering  slab waveguides with a core filled with density gradients of M{\"o}ssbauer nuclei as a gravitational sensor~\cite{leeGravitationallySensitiveStructured2023}. The most comprehensive theoretical treatment so far for layered thin-film nanostructures  based on the Green's function formalism was developed in Ref.~\cite{andrejic2024waveguide}. We use this work as the starting point of our formalism as shown in the following. 

%%%%%%%%%%%%%%%%%%%%%%%%%%%%%%%%%%%%%%%%%%%%%%%%%%%%%%%%%%%%%%%%%%%%%%%%%%%%%%%
\subsection{Macroscopic QED and field-nucleus interaction}
\label{subsec:macroQED}
%%%%%%%%%%%%%%%%%%%%%%%%%%%%%%%%%%%%%%%%%%%%%%%%%%%%%%%%%%%%%%%%%%%%%%%%%%%%%%%
The electromagnetic field in a structured dielectric medium is quantized via the Grüner-Welsch formalism~\cite{gruner1996green,dung1998three,dung2002resonant}, in which
polariton-like excitations are described by bosonic noise-current operators $\hat{\bm{f}}_p(\bm{r},\nu)$, where $p\in\{e,m\}$ labels the electric and magnetic polarization of the noise currents, respectively. They satisfy
\begin{align}
  [\hat{\bm{f}}_p(\bm{r},\nu),\hat{\bm{f}}^\dagger_{p'}(\bm{r}',\nu')]&=\delta_{pp'} \bm{\delta}(\bm{r}-\bm{r}') \delta(\nu-\nu'),
  \label{eq:commutator}\\
  [\hat{\bm{f}}_p(\bm{r},\nu),\hat{\bm{f}}_{p'}(\bm{r}',\nu')]&=0.
\end{align}
Here, $\nu$ is a formal frequency parameter of the noise currents and is not identical to the Fourier frequency $\omega$ of the interacting field. The physical magnetic field is then expressed through the dyadic Green’s function of the macroscopic Maxwell equations~\cite{chew1999waves, buhmann2013dispersion}.

Since the transition is of a magnetic dipole character, the coupling to the electromagnetic field is governed by the magnetic field component. Working in the rotating frame of the nuclear resonance and applying the rotating-wave approximation, the operator equation of motion for the magnetic field takes the compact form~\cite{andrejic2024waveguide}
\begin{align*}
  \hat{\bm{B}}(\bm{r},\omega)   = &\hat{\bm{B}}_{\mathrm{in}}(\bm{r},\omega) + \mu_0 \int d^3r' \rho(\bm{r}')  \\
  &\times \overleftrightarrow{G}_{mm}(\bm{r},\bm{r}',\omega)\cdot \hat{\bm{m}}(\bm{r}',\omega), \numberthis
  \label{eq:field_eom}
\end{align*}
where $\hat{\bm{B}}_{\mathrm{in}}$ is the freely propagating input field, $\hat{\bm{m}}(\bm{r}',\omega)$ the magnetic transition dipole field, $\rho(\bm{r}')$ is the nuclear number density and $\overleftrightarrow{G}_{mm}$ is the Green's function of the macroscopic Maxwell's equations giving the magnetic field response of a magnetic source.  In the linear-response regime, the nuclear magnetisation (split into positive and negative frequency components) can be expressed as a linear susceptibility,
\begin{align}
  \hat{\bm{m}}^+(\bm{r},\omega) &= \frac{1}{\mu_0}\overleftrightarrow{\chi}_m(\omega)\cdot \hat{\bm{B}}^+(\bm{r},\omega),\\
  \overleftrightarrow{\chi}_m(\omega) &= -\frac{\sigma_{\mathrm{res}}}{k_0}\overleftrightarrow{F}(\omega),
  \label{eq:chi}
\end{align}
with the resonant cross-section $\sigma_{\mathrm{res}}$ and the transition wave number $k_0=\omega_0/c$. Neglecting the hyperfine structure for simplicity gives the simple nuclear response tensor~\cite{andrejic2024waveguide, andrejic2021superradiance}
\begin{align}
  \overleftrightarrow{F}(\omega) = \frac{\gamma/2}{\omega + i\gamma/2} \overleftrightarrow{1}.
  \label{eq:F_scalar}
\end{align}
Since $\overleftrightarrow{F}(\omega) \propto \overleftrightarrow{1}$ the polarization dependence drops out and the nuclear response acts effectively like a scalar $F(\omega) = \frac{\gamma/2}{\omega + i\gamma/2}$. 

An external magnetic field lifts the degeneracy of the nuclear sublevels, so that $\overleftrightarrow{F}(\omega)$ becomes an anisotropic tensor with up to six resonances that can couple the two transverse polarizations~\cite{andrejic2024waveguide}. Since the guided modes of the non-resonant structure remain unaffected, our formalism can be extended to this case by including the polarization degree of freedom, which doubles the dimension of the mode space. 

In the time domain, the interference between the split resonances is expected to produce quantum beats on top of the dynamical beats. The spatial mode-beat length $L_{\rm beat}$ is determined by the non-resonant waveguide and remains unchanged. Depending on the field orientation, the two polarizations either evolve independently or are mixed during propagation.

%%%%%%%%%%%%%%%%%%%%%%%%%%%%%%%%%%%%%%%%%%%%%%%%%%%%%%%%%%%%%%%%%%%%%%%%%%%%%%%
\subsection{Waveguide Green's function and guided modes}
\label{subsec:GF_waveguide}
%%%%%%%%%%%%%%%%%%%%%%%%%%%%%%%%%%%%%%%%%%%%%%%%%%%%%%%%%%%%%%%%%%%%%%%%%%%%%%%
The idea of Ref.~\cite{lohse2024nano} is to use an asymptotic expansion of the Green's function in terms of its resonant and non-resonant modes to obtain analytical expressions for the coupling terms. Resonant modes are classified into guided and leaky modes~\cite{lohse2024nano, hu2009understanding}. Guided modes are the normalizable resonant modes. In contrast, leaky modes diverge for either $z\to-\infty$ (bottom-leaky), $z\to\infty$ (top-leaky) or both (double-leaky). The expansion is based on the fact that transverse magnetic and transverse electric modes are approximately degenerate in the hard x-ray regime due to the small refractive index contrasts. Additionally, we can neglect the non-resonant modes, since they are strongly attenuated~\cite{lohse2024nano, lohse2025collective}. Consequently, we are left with the expansion of the guided modes. For a planar slab waveguide with the waveguide axis along $x$ and refractive-index stratification along $z$, the Green's function decomposes into discrete guided modes and a radiative continuum~\cite{lohse2024nano, svidzinsky2008cooperative}. Due to the very weak backscattering of x-rays outside the Bragg condition, we neglect the backward propagating scattered field~\cite{hannon1999coherent,andrejic2024waveguide, lohse2024nano} by replacing $e^{iq_\lambda|x-x'|}\to\Theta(x-x')e^{iq_\lambda(x-x')}$. Therefore we obtain 
\begin{align}
    \overleftrightarrow{G}(\bm{r},\bm{r}',\omega) \approx \bigl(\overleftrightarrow{1}-\hat{x}\otimes\hat{x}\bigr) \sum_{\lambda}
  g_\lambda(z,z') e^{iq_\lambda(x-x')},
  \label{eq:GF_waveguide}
\end{align}
where the radiative contribution has been absorbed into a renormalized decay rate. The guided-mode envelope reads
\begin{align}
  g_\lambda(z,z') = \frac{i}{2q_\lambda} u_\lambda(z)u_\lambda(z').
  \label{eq:g_lambda}
\end{align}
The magnetic Green's function is given by
\begin{align}
  \overleftrightarrow{G}_{mm}(\bm{r},\bm{r}',\omega)=\nabla\times\overleftrightarrow{G}\times\nabla'
  \approx k_0^2 \overleftrightarrow{G}(\bm{r},\bm{r}',\omega).
  \label{eq:Gmm}
\end{align}

The transverse mode functions $u_\lambda(z)$ are eigenfunctions of the Sturm-Liouville problem,
\begin{align}
  \Bigl(\mu(z) \partial_z\mu(z)^{-1}\partial_z + k_0^2 n(z)^2 - q_\lambda^2\Bigr)u_\lambda(z) = 0,
  \label{eq:SL}
\end{align}
where $n(z)=\sqrt{\mu(z)\varepsilon(z)}$ denotes the refractive index. The normalizable eigenfunctions satisfy the biorthogonality relation 
\begin{align}
  \int_{-\infty}^\infty \dd z \mu(z)^{-1}u_\lambda(z) u_{\lambda'}(z) = \delta_{\lambda\lambda'}.
  \label{eq:biorthogonality}
\end{align}
The complex wave numbers $q_\lambda=\mathrm{Re} q_\lambda+i \mathrm{Im} q_\lambda$ determine the phase velocity ($\mathrm{Re} q_\lambda$) and the attenuation ($\mathrm{Im} q_\lambda$) of each guided mode.

%%%%%%%%%%%%%%%%%%%%%%%%%%%%%%%%%%%%%%%%%%%%%%%%%%%%%%%%%%%%%%%%%%%%%%%%%%%%%%%
\subsection{Single-layer, single-mode solution}
\label{subsec:single}
%%%%%%%%%%%%%%%%%%%%%%%%%%%%%%%%%%%%%%%%%%%%%%%%%%%%%%%%%%%%%%%%%%%%%%%%%%%%%%%
In Ref.~\cite{andrejic2024waveguide}, the resonant layer is modeled as a single delta-distribution, $\rho(\bm{r}) = d \delta(z-z_0) \rho_N$, of thickness $d$ and bulk density $\rho_N$ at position $z_0$.  With the on-resonance attenuation coefficient $\xi = \sigma_{\mathrm{res}}\rho_N$ and the dimensionless mode-coupling strength
\begin{align}
  \zeta_\lambda = \frac{k_0 d  u_\lambda(z_0)^2}{q_\lambda},
  \label{eq:xi_single}
\end{align}
we can write the one-dimensional equation of motion
\begin{align}
  \hat{\bm{B}}(x,z_0,\omega) &= \hat{\bm{B}}_{\mathrm{in}}(x,z_0,\omega)\nonumber\\
  & -i\frac{\xi}{2}F(\omega) \int_0^x dx'\sum_\lambda \zeta_\lambda  e^{iq_\lambda(x-x')}\hat{\bm{B}}(x',z_0,\omega).
  \label{eq:eom_single}
\end{align}
For a single mode $\lambda=1$ it reduces to
\begin{align}
  \hat{\bm B}(x,\omega)&=\hat{\bm B}_{\rm in}(x,\omega)\nonumber\\
  &-i\frac{\xi\zeta_1}{2}F(\omega)\int_0^x\dd x' e^{iq_1(x-x')} \hat{\bm B}(x',\omega).
  \label{eq:eom_single_mode}
\end{align}
This has the form of the equation for ordinary nuclear forward scattering, with the attenuation length scaled by $\zeta_1$ and the bulk wave number replaced by $q_1$. The structure is known as Volterra integral equation. We transform it to the propagating frame via $\hat{\bm B}(x,\omega)=e^{iq_1x} \hat{\bm\beta}^{\rm pf}(x,\omega)$, where $\hat{\bm\beta}^{\rm pf}$ ("pf" for propagating frame) is the slowly varying envelope with the carrier phase $e^{iq_1x}$ split off. Since the free field is $\hat{\bm B}_{\rm in}(x,\omega)=e^{iq_1x}\hat{\bm\beta}_{\rm in}(\omega)$ with
$\hat{\bm\beta}_{\rm in}(\omega)=\hat{\bm B}_{\rm in}(0,z_0,\omega)$, the Volterra equation becomes
\begin{align}
  \frac{\dd}{\dd x}\hat{\bm\beta}^{\rm pf}(x,\omega)=-i\frac{\xi\zeta_1}{2}F(\omega) \hat{\bm\beta}^{\rm pf}(x,\omega).
  \label{eq:ode_single}
\end{align}
As a solution we obtain for arbitrary input states
\begin{align}
  \hat{\bm\beta}^{\rm pf}(x,\omega)=\exp\!\left(-i\frac{\gamma/2}{\omega+i\gamma/2} 
  \frac{\xi_{\rm eff}}{2}\right)\hat{\bm\beta}_{\rm in}(\omega),
  \label{eq:beta_op}
\end{align}
where $\xi_{\rm eff}=\xi\zeta_1x$ plays the role of the effective optical depth. We are interested in the expectation value of the field. As we will consider expectation values from this point forward, we drop the angled brackets for convenience and write $\bm B(x,\omega)=\langle\hat{\bm B}(x,\omega)\rangle$ and $\bm\beta^{\rm pf}=\langle\hat{\bm\beta}^{\rm pf}\rangle$. The driving pulse is much shorter than the nuclear lifetime. Following Ref.~\cite{andrejic2024waveguide} we take 
\begin{align}
  \langle\hat{\bm B}_{\rm in}(0,t)\rangle\to\frac{\bm B_0}{\Gamma_0} \delta(t)   \Longleftrightarrow   \bm\beta_{\rm in}=\bm B_{\rm in}(0,\omega)=\frac{\bm B_0}{\Gamma_0},
  \label{eq:pulse}
\end{align}
with peak amplitude $\bm B_0$ and bandwidth $\Gamma_0$. The expectation value of Eq.~\eqref{eq:beta_op} is then
\begin{align}
  \bm\beta^{\rm pf}(x,\omega)=\bm\beta_{\rm in}\exp\!\left(-i\frac{\gamma/2}{\omega+i\gamma/2} \frac{\xi_{\rm eff}}{2}\right).
  \label{eq:beta_freq}
\end{align}
The time-domain solution follows from the Fourier transform of Eq.~\eqref{eq:beta_freq}. Applying the Kagan Fourier transform method~\cite{kagan1979excitation} yields
\begin{align}
  \bm B(x,t)&=\frac{\bm B_0}{\Gamma_0} e^{iq_1x}\Bigg(\delta(t)\nonumber\\
  &\qquad-\Theta(t) e^{-\gamma t/2} \frac{\sqrt{\gamma\xi_{\rm eff}}}{2\sqrt t} 
  J_1\!\big(\sqrt{\gamma\xi_{\rm eff} t}\big)\Bigg),
  \label{eq:single_scattered}
\end{align}
which is the dynamical beat expression known from NFS~\cite{kagan1979excitation,shvyd1999nuclear}.

%%%%%%%%%%%%%%%%%%%%%%%%%%%%%%%%%%%%%%%%%%%%%%%%%%%%%%%%%%%%%%%%%%%%%%%%%%%%%%%
\section{Extension to multiple resonant layers}
\label{sec:multilayer}
%%%%%%%%%%%%%%%%%%%%%%%%%%%%%%%%%%%%%%%%%%%%%%%%%%%%%%%%%%%%%%%%%%%%%%%%%%%%%%%
Building on the single-layer, single-mode result of Sec.~\ref{subsec:single}, we develop a general framework for $N_L$ resonant layers and an arbitrary number $N_\Lambda$ of guided modes. All quantities are expectation values. The polarization is conserved ($\overleftrightarrow{F}(\omega) \propto \overleftrightarrow{1}$), so that $\bm B(x,z,\omega)=\bm e B(x,z,\omega)$ with a fixed unit vector $\bm e$. The mode amplitudes $a_\lambda$, $\beta_\lambda$, $c_\lambda$, $b_\lambda$ are the scalar amplitudes of $B$. Their stacks over $\lambda=1,\ldots,N_\Lambda$ are denoted by $\doubleunderline a(x,\omega)=(a_1,\ldots,a_{N_\Lambda})^\top$, analogously $\doubleunderline c$ and $\doubleunderline b$ and $\doubleunderline B=(\beta_1,\ldots,\beta_{N_\Lambda})^\top$ for the amplitudes $\beta_\lambda$.

%%%%%%%%%%%%%%%%%%%%%%%%%%%%%%%%%%%%%%%%%%%%%%%%%%%%%%%%%%%%%%%%%%%%%%%%%%%%%%%
\subsection{Integral equation of motion}
\label{subsec:eom_multilayer}
%%%%%%%%%%%%%%%%%%%%%%%%%%%%%%%%%%%%%%%%%%%%%%%%%%%%%%%%%%%%%%%%%%%%%%%%%%%%%%%
For $N_L$ resonant layers at positions $z_1,\ldots,z_{N_L}$ with thicknesses $d_1,\ldots,d_{N_L}$ and common bulk density $\rho_N$, the nuclear density reads 
\begin{align}
  \rho(\bm r) = \rho_N\sum_{i=1}^{N_L} d_i \delta(z-z_i).
  \label{eq:rho_multi}
\end{align}
Inserting this into the field equation of motion Eq.~\eqref{eq:field_eom} and applying the forward-scattering approximation $e^{iq_\lambda|x-x'|}\to\Theta(x-x')e^{iq_\lambda(x-x')}$, the field at layer $i$ obeys the Volterra integral equation
\begin{align*}
  \hat{\bm B}(x,z_i,\omega) &= \hat{\bm B}_{\rm in}(x,z_i,\omega) - \frac{i\xi}{2}F(\omega) \int_0^x  dx'\sum_{j=1}^{N_L}\sum_\lambda\\ 
    &\times \zeta_\lambda(z_i,z_j) e^{iq_\lambda(x-x')}\hat{\bm B}(x',z_j,\omega), \numberthis
  \label{eq:eom_multilayer_full}
\end{align*}
with the coupling element
\begin{align}
  \zeta_\lambda(z_i,z_j)=\frac{k_0 d_j u_\lambda(z_i)u_\lambda(z_j)}{q_\lambda}.
\end{align}
As in Sec.~\ref{subsec:single}, we consider the expectation value of the field from this point forward. We drop the hat notation and simply write $\bm B(x,z,\omega)=\langle\hat{\bm B}(x,z,\omega)\rangle$ and $\bm B_{\rm in}=\langle\hat{\bm B}_{\rm in}\rangle$. 
%%%%%%%%%%%%%%%%%%%%%%%%%%%%%%%%%%%%%%%%%%%%%%%%%%%%%%%%%%%%%%%%%%%%%%%%%%%%%%%
\subsection{Input field}
\label{subsec:input}
%%%%%%%%%%%%%%%%%%%%%%%%%%%%%%%%%%%%%%%%%%%%%%%%%%%%%%%%%%%%%%%%%%%%%%%%%%%%%%%
At the waveguide's entrance $x=0$, the incident field is decomposed into guided modes according to
\begin{align}
  \bm B_{\rm in}(x,z,\omega) &= \bm e\sum_\lambda u_\lambda(z)  c_\lambda(x,\omega),\\
  c_\lambda(x,\omega) &=c_\lambda(\omega) e^{iq_\lambda x},
  \label{eq:input_decomp}
\end{align}
with the mode coupling coefficients
\begin{align}
  c_\lambda(\omega) = \int_{-\infty}^\infty \dd z \frac{1}{\mu(z)} u_\lambda(z) 
  \bm e^{*}\!\cdot\bm B_{\rm in}(0,z,\omega).
\end{align}
The case of a $\delta$-pulse in the time domain as input corresponds to a flat spectrum in the frequency domain. If the incident beam is additionally uniform across the waveguide entrance face $\bm B_{\mathrm{in}}(0,z,\omega)=\bm B_0/\Gamma_0$, the coupling coefficients become frequency-independent
\begin{align}
  c_\lambda = \frac{\bm e^{*}\!\cdot\bm B_0}{\Gamma_0}
  \int_{-\infty}^\infty \dd z \frac{1}{\mu(z)} u_\lambda(z).
  \label{eq:c_lambda_plane}
\end{align}
This frequency independence is a property of the expectation value for this pulse. For a symmetric waveguide, antisymmetric modes satisfy $u_\lambda(-z) = -u_\lambda(z)$ and therefore $\int \dd z \mu^{-1}u_\lambda = 0$. This means that antisymmetric modes are not excited by a spatially uniform incident beam.

%%%%%%%%%%%%%%%%%%%%%%%%%%%%%%%%%%%%%%%%%%%%%%%%%%%%%%%%%%%%%%%%%%%%%%%%%%%%%%%
\subsection{Reduction of the Volterra equation to a differential equation}
\label{subsec:reduction}
%%%%%%%%%%%%%%%%%%%%%%%%%%%%%%%%%%%%%%%%%%%%%%%%%%%%%%%%%%%%%%%%%%%%%%%%%%%%%%%
Eq.~\eqref{eq:eom_multilayer_full} carries an $N_L\times N_L$-dimensional memory kernel with
\begin{align}
  \zeta_\lambda(z_i,z_j) = u_\lambda(z_i)  v_{\lambda j}, \qquad
  v_{\lambda j} = \frac{k_0 d_j  u_\lambda(z_j)}{q_\lambda}.
  \label{eq:v_lambda}
\end{align}
This rank-one structure in the layer indices $(i,j)$, for each mode $\lambda$ separately, allows the $N_L$-layer memory integral to be reduced to an $N_\Lambda$-dimensional object. We define the auxiliary mode amplitude 
\begin{align}
  a_\lambda(x,\omega) = \int_0^x \dd x'  e^{iq_\lambda(x-x')} \sum_{j=1}^{N_L} v_{\lambda j}  B(x',z_j,\omega),
  \label{eq:a_def}
\end{align}
with the initial condition $a_\lambda(0,\omega) = 0$. Physically, $a_\lambda(x,\omega)$ is the amplitude of mode $\lambda$ accumulated from the resonant response of all $N_L$ layers up to position $x$, weighted by their local mode overlap and propagated forward with the bare mode phase $e^{iq_\lambda(x-x')}$. Eq.~\eqref{eq:eom_multilayer_full} then becomes purely algebraic,
\begin{align}
  \bm B(x,z_i,\omega) = \bm B_{\rm in}(x,z_i,\omega)
  - \alpha(\omega) \bm e\sum_\lambda u_\lambda(z_i)  a_\lambda(x,\omega),
  \label{eq:field_direct}
\end{align}
such that the $N_L$ layer fields are expressed only through the $N_\Lambda$ auxiliary mode amplitudes $a_\lambda(x,\omega)$. The parameter
\begin{align}
  \alpha(\omega) = \frac{i\xi}{2}F(\omega)
  \label{eq:alpha_def}
\end{align}
determines the light-nucleus coupling. The total field is a superposition of the guided modes at every position, 
\begin{align}
  \bm B(x,z,\omega) &= \bm e\sum_{\lambda}u_\lambda(z) \beta_\lambda(x,\omega),
  \label{eq:B_super_guided}\\
  \beta_\lambda(x,\omega) &= c_\lambda(x,\omega)-\alpha(\omega) a_\lambda(x,\omega).
  \label{eq:beta_def}
\end{align}
We denote with $\beta_\lambda$ the amplitude of the total field in mode $\lambda$. The first term is the freely propagating input, the second part is generated by the nuclei. In contrast to the amplitude $\bm\beta^{\rm pf}$ of the single-mode section, which refers to the frame propagating with $e^{iq_1x}$, the amplitudes $\beta_\lambda$ include the propagation phase $e^{iq_\lambda x}$.

We now eliminate the remaining integral in Eq.~\eqref{eq:a_def} by differentiating and applying Leibniz's rule. Substituting Eq.~\eqref{eq:field_direct} for $B(x,z_j,\omega)$ closes the system in terms of the frequency- and layer-independent non-Hermitian mode-overlap matrix
\begin{align}
  K_{\lambda\lambda'} = \sum_{j=1}^{N_L}v_{\lambda j} u_{\lambda'}(z_j) = \sum_{j=1}^{N_L}\frac{k_0 d_j}{q_\lambda} u_\lambda(z_j)u_{\lambda'}(z_j),
  \label{eq:Gamma}
\end{align}
which encodes the full layer geometry. Collecting the $N_\Lambda$ auxiliary amplitudes into the mode-space stack vectors $\doubleunderline a(x,\omega)$ and $\doubleunderline c(x,\omega)$, one obtains the closed, first-order linear system
\begin{align}
  \frac{\dd}{\dd x}\doubleunderline a(x,\omega) = H(\omega) \doubleunderline a(x,\omega) + K \doubleunderline c(x,\omega),
  \label{eq:a_ode}
\end{align}
with the $N_\Lambda\times N_\Lambda$ matrix
\begin{align*}
  H_{\lambda\lambda'}(\omega) &= i q_\lambda\delta_{\lambda\lambda'} -  \alpha(\omega)K_{\lambda\lambda'}\\
  &= \big(iQ - \alpha(\omega)K\big)_{\lambda\lambda'}, \numberthis
  \label{eq:H_def}
\end{align*}
and $Q={\rm diag}(q_1,\ldots,q_{N_\Lambda})$.

%%%%%%%%%%%%%%%%%%%%%%%%%%%%%%%%%%%%%%%%%%%%%%%%%%%%%%%%%%%%%%%%%%%%%%%%%%%%%%%
\subsection{Applying van Loan's method}
\label{subsec:vanloan}
%%%%%%%%%%%%%%%%%%%%%%%%%%%%%%%%%%%%%%%%%%%%%%%%%%%%%%%%%%%%%%%%%%%%%%%%%%%%%%%
Eq.~\eqref{eq:a_ode} is an inhomogeneous linear ordinary differential equation (ODE) driven by the freely propagating input $\doubleunderline c(x,\omega)$. Following van Loan's method~\cite{van1978computing}, we append the trivially solvable equation for the driving term itself, $\dd\doubleunderline c/\dd x = iQ \doubleunderline c$, forming the stacked vector $\doubleunderline y(x) = (\doubleunderline a(x,\omega),\doubleunderline c(x,\omega))^\top$. The combined system is homogeneous, $\dd\doubleunderline y/\dd x=\mathcal M(\omega) \doubleunderline y$, with the exact solution $\doubleunderline y(x)=\exp[\mathcal M(\omega)x] \doubleunderline y(0)$ and $\doubleunderline y(0)=(\doubleunderline 0,\doubleunderline c(0,\omega))^\top$.

For mm-scale propagation lengths, $\mathcal M(\omega)$ is dominated by the rapidly oscillating carrier phase $k_0 x$ shared by all guided modes. We factor this out before exponentiating for numerical conditioning. We define $\bar q = N_\Lambda^{-1}\sum_\lambda{\rm Re}(q_\lambda)$, the mode-index difference $\delta Q = Q-\bar q \mathds{1}$, $H^{\rm sh}(\omega)=H(\omega)-i\bar q \mathds{1}$ and the block matrix
\begin{align}
  \mathcal M^{\rm sh}(\omega) = \begin{pmatrix}H^{\rm sh}(\omega) & K\\ 0 & i \delta Q\end{pmatrix},
  \label{eq:vanloan_shifted}
\end{align}
solving the equation
\begin{align}
  \doubleunderline y(x) = e^{i\bar q x}\exp\!\big[\mathcal M^{\rm sh}(\omega) x\big] \doubleunderline y(0).
\end{align}
Hence only the small mode-index differences of $q_\lambda$ enter the exponentiated matrix. The physical field follows from Eq.~\eqref{eq:beta_def}. As a consistency check we switch off the light-nucleus coupling, Eq.~\eqref{eq:alpha_def}, by studying the limit $\alpha(\omega)\to0$. Consequently, Eq.~\eqref{eq:a_ode} reduces to a driven free propagation, so $a_\lambda(x,\omega)$ stays finite while its prefactor $\alpha(\omega)$ vanishes. Hence $\beta_\lambda(x,\omega)\to c_\lambda(x,\omega)$ recovers the free input field of Eq.~\eqref{eq:input_decomp}.

%%%%%%%%%%%%%%%%%%%%%%%%%%%%%%%%%%%%%%%%%%%%%%%%%%%%%%%%%%%%%%%%%%%%%%%%%%%%%%%
\subsection{Thick resonant layers}
\label{subsec:sublayers}
%%%%%%%%%%%%%%%%%%%%%%%%%%%%%%%%%%%%%%%%%%%%%%%%%%%%%%%%%%%%%%%%%%%%%%%%%%%%%%%
The point-source model of Eq.~\eqref{eq:rho_multi} neglects the variation of the mode profiles across a layer. To account for the finite thickness, we replace the delta distributions by a box density, $\rho(\bm r)=\rho_N \Theta(z)$ with $\Theta(z)=\sum_j\Theta_j(z)$ and $\Theta_j(z)=1$ for $|z-z_j|<d_j/2$ and $0$ otherwise. This replacement leaves the equation of motion Eq.~\eqref{eq:a_ode} unchanged, with the overlap matrix
\begin{align}
  K_{\lambda\lambda'}=\frac{k_0}{q_\lambda}\int_{-\infty}^{\infty}\dd z \Theta(z) u_\lambda(z)u_{\lambda'}(z).
  \label{eq:Gamma_thick}
\end{align}
Note that both mode profiles are integrated over the layer. For $d_j\to0$, Eq.~\eqref{eq:Gamma_thick} reduces to the thin-layer expression Eq.~\eqref{eq:Gamma}.

We evaluate the integral by $n$-point Gauss-Legendre quadrature in each layer. The sublayer nodes are merely quadrature points such that $K$ remains an $N_\Lambda\times N_\Lambda$ matrix and $n=1$ reproduces the thin-layer limit. Because the mode profile $u_\lambda$ is analytic within a homogeneous layer, the quadrature converges fast. For $n=6$, the relative change of $K$ with increasing $n$ is below $10^{-9}$ for the structures considered here.

%%%%%%%%%%%%%%%%%%%%%%%%%%%%%%%%%%%%%%%%%%%%%%%%%%%%%%%%%%%%%%%%%%%%%%%%%%%%%%%
\section{Field reconstruction and detector response}
\label{sec:multilayer_detection}
%%%%%%%%%%%%%%%%%%%%%%%%%%%%%%%%%%%%%%%%%%%%%%%%%%%%%%%%%%%%%%%%%%%%%%%%%%%%%%%
The multilayer, multi-mode formalism of Sec.~\ref{sec:multilayer} determines the mode-space amplitudes $\doubleunderline a(x,\omega)$ and hence the mode amplitudes $\beta_\lambda(x,\omega)$ of Eq.~\eqref{eq:beta_def} on a frequency grid for any propagation length $x$. We now assemble these into the full transverse field, propagate it into the far zone and define the detector observables used to characterize the emission of an arbitrary number of layers and guided modes.

Measured quantities are quadratic in the field and involve the Hermitian overlap matrix
\begin{align}
  S_{\lambda\lambda'}=\int_{-\infty}^{\infty}\dd z \mu(z)^{-1} u_\lambda^{*}(z) u_{\lambda'}(z),
  \label{eq:overlap}
\end{align}
in contrast to the biorthogonality relation Eq.~\eqref{eq:biorthogonality}. For a field $\bm B(x,z,\omega)=\bm e\sum_\lambda u_\lambda(z)\beta_\lambda(x,\omega)$ the spatially integrated intensity is therefore
\begin{align}
  \int \dd z \mu(z)^{-1}|\bm B|^2=\sum_{\lambda\lambda'}\beta_\lambda^{*}S_{\lambda\lambda'}\beta_{\lambda'}=\doubleunderline B^\dagger S \doubleunderline B .
  \label{eq:intensity_S}
\end{align}
Here $\dagger$ denotes the conjugate transpose of the amplitude stack. In the weakly absorbing waveguides considered here, the mode profiles $u_\lambda$ are real up to small imaginary parts, so that $S\approx\mathds{1}$. The off-diagonal elements determine the cross terms between modes in all intensity expressions below.

%%%%%%%%%%%%%%%%%%%%%%%%%%%%%%%%%%%%%%%%%%%%%%%%%%%%%%%%%%%%%%%%%%%%%%%%%%%%%%%
\subsection{Far-field propagation}
\label{subsec:farfield_propagation}
%%%%%%%%%%%%%%%%%%%%%%%%%%%%%%%%%%%%%%%%%%%%%%%%%%%%%%%%%%%%%%%%%%%%%%%%%%%%%%%
To relate the transverse field of Eq.~\eqref{eq:B_super_guided} to a far-field detector behind the exit face at $x=L$, we propagate the exit-face field to the observation angle $\theta$ (measured relative to the waveguide axis) via a Fraunhofer transformation~\cite{lohse2026interferometric},
\begin{align*}
  \tilde{\bm B}(\theta,\omega) &= \int \dd z  \bm B(L,z,\omega) e^{-ik_0\theta z}\\
  &= \bm e\sum_\lambda \tilde u_\lambda(\theta) \beta_\lambda(L,\omega), \numberthis
  \label{eq:fraunhofer_full}
\end{align*}
with the angular mode profiles
\begin{align}
  \tilde u_\lambda(\theta)=\int \dd z  u_\lambda(z) e^{-ik_0\theta z}.
  \label{eq:u_tilde}
\end{align}
Eq.~\eqref{eq:fraunhofer_full} retains the full frequency dependence of the resonant field.

%%%%%%%%%%%%%%%%%%%%%%%%%%%%%%%%%%%%%%%%%%%%%%%%%%%%%%%%%%%%%%%%%%%%%%%%%%%%%%%
\subsection{Detector observables}
\label{subsec:detector_observables}
%%%%%%%%%%%%%%%%%%%%%%%%%%%%%%%%%%%%%%%%%%%%%%%%%%%%%%%%%%%%%%%%%%%%%%%%%%%%%%%
All observables below follow from Eqs.~\eqref{eq:B_super_guided} and~\eqref{eq:fraunhofer_full}. For the time-resolved quantities, we subtract the frequency-independent asymptote of the field, obtained by setting $\alpha(\omega)\to0$, 
\begin{align}
  \bm B^{\rm free}(x,z,\omega) = \bm e\sum_{\lambda=1}^{N_\Lambda} u_\lambda(z)  c_\lambda(x,\omega),
  \label{eq:field_free}
\end{align}
prior to the temporal Fourier transform. Eq.~\eqref{eq:field_free} follows directly from Eq.~\eqref{eq:B_super_guided}, since $\beta_\lambda(x,\omega)\to c_\lambda(x,\omega)$ in this limit. Note that $c_\lambda(x,\omega)=c_\lambda e^{iq_\lambda x}$ contains the intrinsic, nucleus-independent attenuation of mode $\lambda$ through $\mathrm{Im} q_\lambda$. The subtraction isolates the delayed nuclear response from the prompt, nonresonant transmission of the exciting pulse, whose Fourier transform would otherwise give rise to a $\delta$-singularity at $t=0$. This method is known and similar to techniques applied in phase determination protocols for nuclear resonant scattering \cite{coussement1996time, callens2005phase, yuan2025nuclear}. 

%%%%%%%%%%%%%%%%%%%%%%%%%%%%%%%%%%%%%%%%%%%%%%%%%%%%%%%%%%%%%%%%%%%%%%%%%%%%%%%
\subsubsection{Angle-integrated, time-resolved flux}
\label{subsubsec:angleintegrated_flux}
%%%%%%%%%%%%%%%%%%%%%%%%%%%%%%%%%%%%%%%%%%%%%%%%%%%%%%%%%%%%%%%%%%%%%%%%%%%%%%%
A detector with full transverse acceptance and no angular discrimination records
\begin{align*}
  I_{\rm t}(x,t)=\int &\dd z \mu(z)^{-1}\bigg|\int\frac{\dd\omega}{2\pi} \big[\bm B(x,z,\omega)\\
  &-\bm B^{\rm free}(x,z,\omega)\big]e^{-i\omega t}\bigg|^2\\
  &=\doubleunderline b(x,t)^\dagger S \doubleunderline b(x,t) \numberthis ,
  \label{eq:I_det_time_mu1}
\end{align*}
with the mode amplitudes
\begin{align}
  b_\lambda(x,t)=\int\frac{\dd\omega}{2\pi} \big[\beta_\lambda(x,\omega)-c_\lambda(x,\omega)\big]e^{-i\omega t}.
\end{align}
Eq.~\eqref{eq:I_det_time_mu1} decomposes into the contribution of each mode and the interference between modes,
\begin{align}
  I_{\rm t}(x,t)=\sum_{\lambda}S_{\lambda\lambda}|b_\lambda|^2
  +\sum_{\lambda<\lambda'}2 \mathrm{Re}\big[b_\lambda^{*}S_{\lambda\lambda'}b_{\lambda'}\big].
  \label{eq:mode_decomposition_1}
\end{align}
Here $b_\lambda$ already contains any amplitude transferred to mode $\lambda$ through the off-diagonal elements of $K$, i.e. mode mixing in the propagation is retained.

%%%%%%%%%%%%%%%%%%%%%%%%%%%%%%%%%%%%%%%%%%%%%%%%%%%%%%%%%%%%%%%%%%%%%%%%%%%%%%%
\subsubsection{Angle- and time-resolved flux}
\label{subsubsec:angletime_flux}
%%%%%%%%%%%%%%%%%%%%%%%%%%%%%%%%%%%%%%%%%%%%%%%%%%%%%%%%%%%%%%%%%%%%%%%%%%%%%%%
A detector that resolves both the emission angle and the delay time can resolve the interference of several guided modes in the far field. In this case, the $z$-integration of Eq.~\eqref{eq:I_det_time_mu1} is replaced by an evaluation at a fixed observation angle $\theta$, performed before the temporal Fourier transform,
\begin{align}
  I_{\rm ang}(\theta,t) = \left|\int\frac{\dd\omega}{2\pi}\big[\tilde{\bm B}(\theta,\omega)-\tilde{\bm B}^{\rm free}(\theta,\omega)\big]e^{-i\omega t}\right|^2,
  \label{eq:I_det_angle_time}
\end{align}
with $\tilde{\bm B}(\theta,\omega)$ from Eq.~\eqref{eq:fraunhofer_full} and $\tilde{\bm B}^{\rm free}(\theta,\omega)$ its Fraunhofer transform, obtained by inserting Eq.~\eqref{eq:field_free} in place of $\bm B(L,z,\omega)$. Eq.~\eqref{eq:I_det_angle_time} is a two-dimensional observable that retains at every angle $\theta$ and delay $t$ the coherent superposition of all $N_\Lambda$ guided modes.

Appendix~\ref{app:separability} derives the conditions under which Eq.~\eqref{eq:I_det_angle_time} factorizes into an angular and a temporal factor. This is the case if a single mode contributes or if all contributing modes share the same temporal dependence. A time-dependent fringe pattern therefore requires the contribution of at least two modes with different dynamics and is a clear signature of multi-mode dynamics.

%%%%%%%%%%%%%%%%%%%%%%%%%%%%%%%%%%%%%%%%%%%%%%%%%%%%%%%%%%%%%%%%%%%%%%%%%%%%%%%
\subsubsection{Transmission spectrum}
\label{subsubsec:transmission}
%%%%%%%%%%%%%%%%%%%%%%%%%%%%%%%%%%%%%%%%%%%%%%%%%%%%%%%%%%%%%%%%%%%%%%%%%%%%%%%
In addition to the time-resolved observables, we also compute the stationary transmission, in analogy to the energy-resolved transmission measured in Ref.~\cite{lohse2026interferometric}. For a waveguide of length $L$ we define this as the ratio of the spatially integrated intensity behind the waveguide to that of an identical waveguide without nuclei, i.e. the free-field contribution,
\begin{align}
  T(L,\omega)&=\frac{I_{\rm tr}(L,\omega)}{I_{\rm free}(L)},\\
  I_{\rm tr}(L,\omega)&=\int \dd z \mu(z)^{-1}\big|\bm B(L,z,\omega)\big|^2 \nonumber \\
  &=\doubleunderline B^\dagger(L,\omega) S \doubleunderline B(L,\omega),\\
  I_{\rm free}(L)&=\doubleunderline c^\dagger(L) S \doubleunderline c(L).
  \label{eq:transmission}
\end{align}
Both intensities contain the intrinsic attenuation of the guided modes through $\mathrm{Im} q_\lambda$. Since $c_\lambda$ and $q_\lambda$ do not depend on $\omega$ (cf. Eq.~\eqref{eq:c_lambda_plane}), $I_{\rm free}(L)$ is a single number for each length. Moreover $T\to1$ far from the resonance, where $\alpha(\omega)\to0$. The attenuation and nuclear coupling enter through $H(\omega)$, defined in Eq.~\eqref{eq:H_def}.

Analogously to Eq.~\eqref{eq:mode_decomposition_1}, $T$ decomposes into pure mode contributions and their interference terms,
\begin{align}
  T(L,\omega)&=\sum_{\lambda}T_\lambda+\sum_{\lambda<\lambda'}T_{\lambda\lambda'},\\
  T_\lambda&=\frac{S_{\lambda\lambda} |\beta_\lambda(L,\omega)|^2}{I_{\rm free}(L)},\\
  T_{\lambda\lambda'}&=\frac{2 \mathrm{Re}\big[\beta_\lambda^{*}S_{\lambda\lambda'}\beta_{\lambda'}\big]}{I_{\rm free}(L)}.
  \label{eq:transmission_mode}
\end{align}
Far from the resonance, $T_\lambda\to S_{\lambda\lambda}|c_\lambda(L)|^2/I_{\rm free}(L)$ is the share of mode $\lambda$ in the free field. A mode forming a quantum optical dark state, which is not coupled to the nuclei, has a frequency-independent $T_\lambda$ contribution (cf.\ Sec.~\ref{subsec:setupD}).

%%%%%%%%%%%%%%%%%%%%%%%%%%%%%%%%%%%%%%%%%%%%%%%%%%%%%%%%%%%%%%%%%%%%%%%%%%%%%%%
\subsubsection{Mode decomposition of the angle- and time-resolved signal}
\label{subsubsec:angle_mode_decomposition}
%%%%%%%%%%%%%%%%%%%%%%%%%%%%%%%%%%%%%%%%%%%%%%%%%%%%%%%%%%%%%%%%%%%%%%%%%%%%%%%
Eq.~\eqref{eq:I_det_angle_time} has the same structure as Eq.~\eqref{eq:mode_decomposition_1}, but due to the angular resolution, the interference between modes is no longer suppressed by the small off-diagonal elements of $S$. The angular profiles $\tilde u_\lambda(\theta)$, Eq.~\eqref{eq:u_tilde}, are not orthogonal at a fixed angle or within a finite angular window, so that such a window generally admits contributions from more than one mode, even if their coupling through $K$ is negligible. The cross terms must therefore be kept explicitly. With the mode amplitudes $b_\lambda(L,t)$ defined above and the angle-resolved mode fields
\begin{align}
  \tilde{\bm B}_\lambda(\theta,t)=\bm e \tilde u_\lambda(\theta) b_\lambda(L,t),
\end{align}
the linearity of the Fraunhofer and Fourier transforms yields the exact identity
\begin{align}
  I_{\rm ang}(\theta,t)&=\sum_{\lambda}I_{\rm ang}^{(\lambda)}(\theta,t)
  +\sum_{\lambda<\lambda'}I_{\rm ang}^{(\lambda\lambda')}(\theta,t),\\
  I_{\rm ang}^{(\lambda)}&=\big|\tilde{\bm B}_\lambda\big|^2,\\
  I_{\rm ang}^{(\lambda\lambda')}&=2 \mathrm{Re}\big[\tilde{\bm B}_\lambda\cdot\tilde{\bm B}_{\lambda'}^{*}\big].
  \label{eq:angle_mode_decomp}
\end{align}
The pure terms $I_{\rm ang}^{(\lambda)}$ are non-negative, whereas the interference terms $I_{\rm ang}^{(\lambda\lambda')}$ are signed and can be negative. Positive values correspond to constructive and negative values to destructive interference. To quantify the contribution of each term $X\in\{(\lambda),(\lambda\lambda')\}$ to the total signal, we define the weight
\begin{align}
  w_X=\frac{\iint \dd\theta \dd t  I_{\rm ang}^{X}(\theta,t)}
  {\iint \dd\theta \dd t  I_{\rm ang}(\theta,t)} .
  \label{eq:weights}
\end{align}
We have chosen this definition such that the interference terms enter with their sign and the weights for the interference can be negative as well. This guarantees that the sum of the weights of all pure and interference terms add up to exactly $100 \%$.

%%%%%%%%%%%%%%%%%%%%%%%%%%%%%%%%%%%%%%%%%%%%%%%%%%%%%%%%%%%%%%%%%%%%%%%%%%%%%%%
\begin{table*}[t]
  \caption{Investigated waveguide structures. Layer thicknesses are given in nm and "Fe" denotes $^{57}$Fe unless stated otherwise. All structures are surrounded by top and bottom molybdenum layers which are idealized as infinitely thick.}
  \label{tab:setups}
  \begin{ruledtabular}
  \begin{tabular}{lccl}
    Setup & $N_\Lambda$ & $N_L$ & Layer sequence (core) \\
    \hline
    A (symmetric)                  & 2 & 2 & B$_4$C(4.5)/Fe(0.5)/B$_4$C(10)/Fe(0.5)/B$_4$C(4.5) \\
    A (asymmetric filler)          & 2 & 2 & B$_4$C(4.5)/Fe(0.5)/B$_4$C(5.2)/Fe(0.5)/B$_4$C(9.3) \\
    A (asymmetric Fe)              & 2 & 2 & B$_4$C(4.5)/Fe(2.5)/B$_4$C(10)/Fe(0.5)/B$_4$C(4.5) \\
    B                              & 3 & 2 & B$_4$C(12)/Fe(1)/B$_4$C(5)/Fe(1)/B$_4$C(12) \\
    C                              & 3 & 5 & B$_4$C(2)/Fe(1)/B$_4$C(12)/Fe(1)/B$_4$C(1)/Fe(1)/B$_4$C(1)/Fe(1)/B$_4$C(12)/Fe(1)/B$_4$C(2) \\
    D (center layer $^{57}$Fe)     & 3 & 3 & B$_4$C(7.9)/Fe(1)/B$_4$C(6.1)/Fe(1)/B$_4$C(6.1)/Fe(1)/B$_4$C(7.9) \\
    D (center layer $^{56}$Fe)     & 3 & 2 & B$_4$C(7.9)/Fe(1)/B$_4$C(6.1)/$^{56}$Fe(1)/B$_4$C(6.1)/Fe(1)/B$_4$C(7.9) \\
  \end{tabular}
  \end{ruledtabular}
\end{table*}
\begin{figure*}[t]
    \centering
    \subfloat[Symmetric\label{fig:modes_setupA_symm}]{\includegraphics[width=0.32\textwidth]{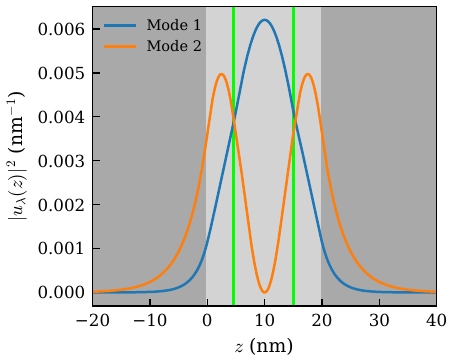}}
    \hfill
    \subfloat[Asymmetric filler\label{fig:modes_setupA_filler}]{\includegraphics[width=0.32\textwidth]{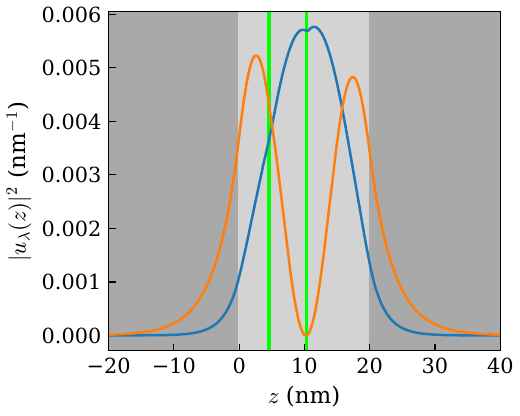}}
    \hfill
    \subfloat[Asymmetric Fe\label{fig:modes_setupA_fe}]{\includegraphics[width=0.32\textwidth]{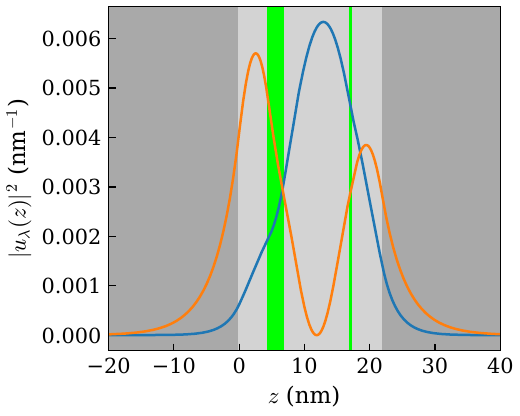}}
    \caption{Guided-mode profiles $|u_\lambda(z)|^2$ of the two-mode, two-layer structures: (a) symmetric Setup A, (b) asymmetric filler widths and (c) asymmetric thickness of the Fe layers.}
    \label{fig:modes_setupA}
\end{figure*}
%%%%%%%%%%%%%%%%%%%%%%%%%%%%%%%%%%%%%%%%%%%%%%%%%%%%%%%%%%%%%%%%%%%%%%%%%%%%%%%
%%%%%%%%%%%%%%%%%%%%%%%%%%%%%%%%%%%%%%%%%%%%%%%%%%%%%%%%%%%%%%%%%%%%%%%%%%%%%%%
\section{Numerical results}
\label{sec:waveguide_structures}
%%%%%%%%%%%%%%%%%%%%%%%%%%%%%%%%%%%%%%%%%%%%%%%%%%%%%%%%%%%%%%%%%%%%%%%%%%%%%%%
In this Section, we apply the theoretical framework to several numerical example structures that host different numbers of modes and layers. Their layer sequences are summarized in Tab.~\ref{tab:setups} and the respective in-coupling coefficients in Tabs.~\ref{tab:Setup_A_c} and~\ref{tab:results_2}. All mode profiles and propagation constants are computed with xwglib~\cite{xwglib, lohse2024nano}.
%%%%%%%%%%%%%%%%%%%%%%%%%%%%%%%%%%%%%%%%%%%%%%%%%%%%%%%%%%%%%%%%%%%%%%%%%%%%%%%
\subsection{Setup A: Two modes, two layers}
\label{subsec:setupA}
%%%%%%%%%%%%%%%%%%%%%%%%%%%%%%%%%%%%%%%%%%%%%%%%%%%%%%%%%%%%%%%%%%%%%%%%%%%%%%%
First, we consider a symmetric waveguide with two resonant layers that hosts two guided modes. Molybdenum cladding layers surround the structure listed in Tab.~\ref{tab:setups}. Fig.~\ref{fig:modes_setupA}(a) shows the numerical guided-mode profiles. The structure is highly symmetric: Mode 1 is symmetric and mode 2 is antisymmetric with a node at the center of the waveguide. Because of this node, mode 2 is only very weakly driven by the spatially uniform incident field, which is reflected in its small in-coupling coefficient (Tab.~\ref{tab:Setup_A_c}). Following Ref.~\cite{andrejic2024waveguide}, we neglect the leaky modes in all considered setups because of their stronger attenuation compared to the guided modes.

Next, we study how a variation of the geometry affects the system. We break the symmetry either by changing the filler widths [cf. Tab.~\ref{tab:setups} Setup A (asymmetric filler)], or by changing the thickness of one resonant layer [cf. Tab.~\ref{tab:setups} Setup A (asymmetric Fe)]. In both cases, the structure is no longer symmetric along the stacking axis. Consequently, the in-coupling coefficients change and mode 2 is driven more strongly, although mode 1 remains clearly dominant (Tab.~\ref{tab:Setup_A_c}).

%%%%%%%%%%%%%%%%%%%%%%%%%%%%%%%%%%%%%%%%%%%%%%%%%%%%%%%%%%%%%%%%%%%%%%%%%%%%%%%%%%%%%%%%%%%%%%%%%%%%%%%%%%%%%%%
\begin{table*}[t]
  \caption{In-coupling coefficients $c_\lambda$ of the two-mode structures of Setup~A.}
  \label{tab:Setup_A_c}
  \begin{ruledtabular}
  \begin{tabular}{lcc}
    Configuration & $c_1$ & $c_2$ \\
    \hline
    Setup A (symmetric)
      & $5.2455 + 2.6601\times10^{-2} \mathrm{i}$
      & $6.5817\times10^{-8} - 1.2732\times10^{-8} \mathrm{i}$ \\
    Asymmetric filler
      & $5.2865 + 2.4504\times10^{-2} \mathrm{i}$
      & $1.9896\times10^{-1} - 9.9837\times10^{-3} \mathrm{i}$ \\
    Asymmetric Fe
      & $5.3427 + 3.1280\times10^{-2} \mathrm{i}$
      & $8.5755\times10^{-1} - 3.2677\times10^{-2} \mathrm{i}$ \\
  \end{tabular}
  \end{ruledtabular}
\end{table*}

\begin{figure*}[t]
    \centering
    \subfloat[]{\includegraphics[width=0.32\textwidth]{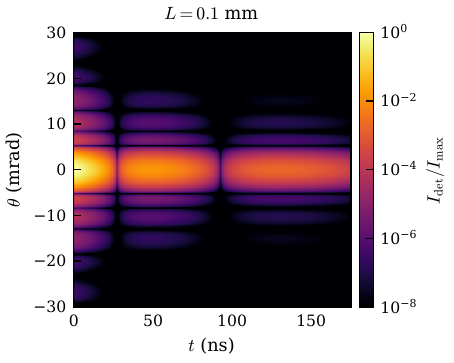}\label{fig:angle_time_setupA_L01}}
    \hfill
    \subfloat[]{\includegraphics[width=0.32\textwidth]{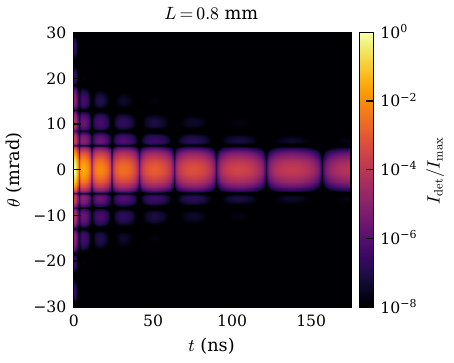}\label{fig:angle_time_setupA_L08}}
    \hfill
    \subfloat[]{\includegraphics[width=0.32\textwidth]{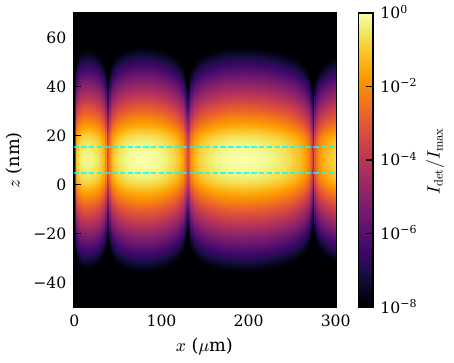}\label{fig:intensity_xz_Setup_A}}
    \caption{Angle- and time-resolved intensity $I_{\rm det}(\theta,t)$ of the symmetric Setup A for (a) $L=0.1$ mm and (b) $L=0.8$ mm. Both maps are normalized to their maximum and shown on a logarithmic color scale.  (c) Intensity distribution inside the waveguide along the stacking and propagation axes. The turquoise dashed lines mark the layer positions.}
    \label{fig:angle_time_setupA}
\end{figure*}
%%%%%%%%%%%%%%%%%%%%%%%%%%%%%%%%%%%%%%%%%%%%%%%%%%%%%%%%%%%%%%%%%%%%%%%%%%%%%%%%%%%%%%%%%%%%%%%%%%%%%%%%%%%%%%%

Based on these structures, we now can discuss several observables and how the geometric changes become visible in an experiment. We start with the angle- and time-resolved intensity. Figs.~\ref{fig:angle_time_setupA_L01}-\ref{fig:angle_time_setupA_L08} show the color-coded intensity distribution for two lengths of the symmetric Setup A. We observe a pronounced maximum at $\theta=0$ mrad, while the side maxima become weaker for larger angles and longer times. For both lengths, the intensity factorizes into an angular and a temporal part, as discussed in Sec.~\ref{subsubsec:angletime_flux}. This reflects the fact that only mode 1 is driven, so that no mode-mediated interference occurs. A longer waveguide squeezes the pattern along the time axis because of the larger optical depth. Consequently, more intensity minima appear along the time axis, while the extent along the angle axis remains the same.

%%%%%%%%%%%%%%%%%%%%%%%%%%%%%%%%%%%%%%%%%%%%%%%%%%%%%%%%%%%%%%%%%%%%%%%%%%%%%%%
\begin{figure*}[t]
    \centering
    \subfloat[Asymmetric filler\label{fig:modes_setupA_asymm_angle_0.1}]{\includegraphics[width=0.25\textwidth]{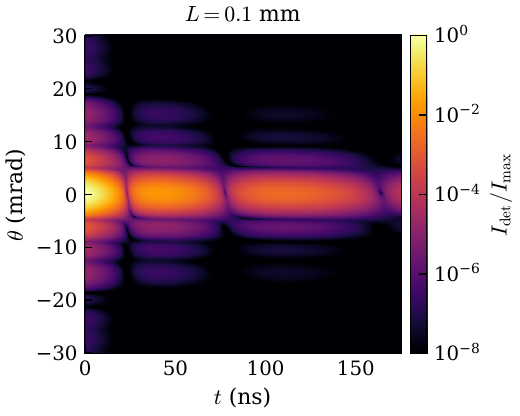}}
    \hfill
    \subfloat[Asymmetric filler\label{fig:modes_setupA_asymm_angle_0.8}]{\includegraphics[width=0.25\textwidth]{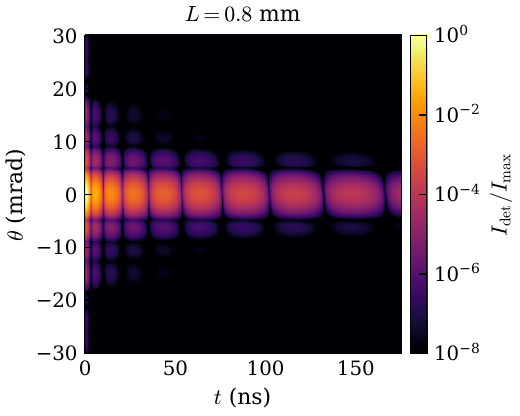}}
    \hfill
    \subfloat[Asymmetric Fe\label{fig:modes_setupA_asymm_time_angle_0.1}]{\includegraphics[width=0.25\textwidth]{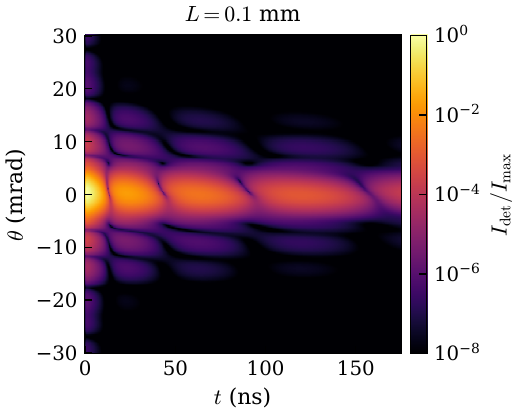}}
    \hfill
    \subfloat[Asymmetric Fe\label{fig:modes_setupA_asymm_time_angle_0.8}]{\includegraphics[width=0.25\textwidth]{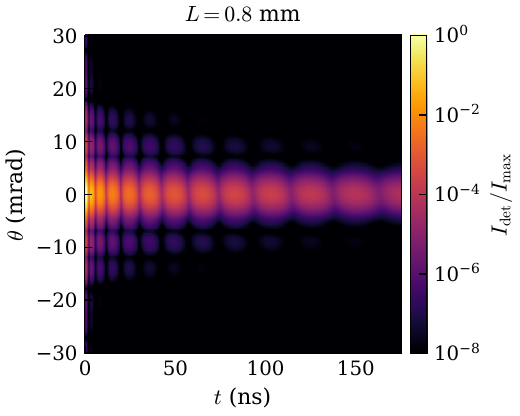}}
    \caption{Angle- and time-resolved intensity $I_{\rm det}(\theta,t)$ of the asymmetric variants of Setup A, with asymmetric filler widths (a,b) and asymmetric Fe thickness (c,d) for $L=0.1$ mm (a,c) and $L=0.8$ mm (b,d). All maps are normalized to their respective maximum.}
    \label{fig:2_modes_2_layers_asymm}
\end{figure*}
%%%%%%%%%%%%%%%%%%%%%%%%%%%%%%%%%%%%%%%%%%%%%%%%%%%%%%%%%%%%%%%%%%%%%%%%%%%%%%%
Fig.~\ref{fig:2_modes_2_layers_asymm} shows the same simulation for the two asymmetric variants. For the short waveguide ($L=0.1$ mm) (panel (a)/(c)), the factorization into angle and time no longer holds. Instead, we observe time-dependent, curved fringes and the clear block structure of the symmetric waveguide is lost. The curvature is visible in the principal maximum as well as in the side maxima. For longer waveguides, the modes are attenuated differently, so that we expect the dominant mode to survive while mode 2 is filtered out. As a check, we study the angle-time spectrum for $L=0.8$ mm in panels (b) and (d). In both asymmetric cases, the block structure is more pronounced than for $L=0.1$ mm but not as clean as in the symmetric Setup A (Fig.~\ref{fig:angle_time_setupA}). We again find the squeezing along the time axis, i.e. more minima along the time axis. The far field of the waveguide with different Fe thicknesses is blurrier, with less clearly separated blocks, than that of the waveguide with asymmetric filler. This indicates that mode 2 still contributes noticeably, which is  in line with its larger in-coupling coefficient (Tab.~\ref{tab:Setup_A_c}).

Integrating over the angle yields a single time spectrum. To assess multi-mode effects, we compare the full multi-mode spectrum with the contribution of the first mode alone. In general, the full spectrum differs from the single-mode result only by small shifts and less pronounced dips, which makes multi-mode effects hard to identify in the time spectrum alone. A more sensitive probe is the intensity as a function of the propagation coordinate at a fixed delay time, as discussed in Ref.~\cite{andrejic2024waveguide}. Consider a waveguide in which two guided modes with wave numbers $q_1$ and $q_2$ are sufficiently dominant. The scattered field at position $x$ is then a superposition of two mode contributions that acquire a growing relative phase
\begin{align}
    \Delta\phi(x) &= \mathrm{Re} (q_1 - q_2) x = 2 \delta q x , \\
    \delta q &=\frac{1}{2} \mathrm{Re} (q_1-q_2).
    \label{eq:phase_difference}
\end{align}
This has different consequences depending on whether one observes the field in the time domain at fixed $x$ or in the spatial domain at fixed time $t$.

\begin{figure*}[t]
    \centering
    \subfloat[]{\includegraphics[width=0.32\textwidth]{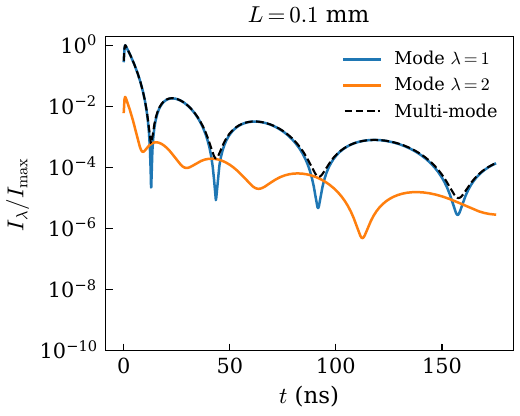}\label{fig:setupA_Fe_decomp}}
    \hfill
    \subfloat[]{\includegraphics[width=0.32\textwidth]{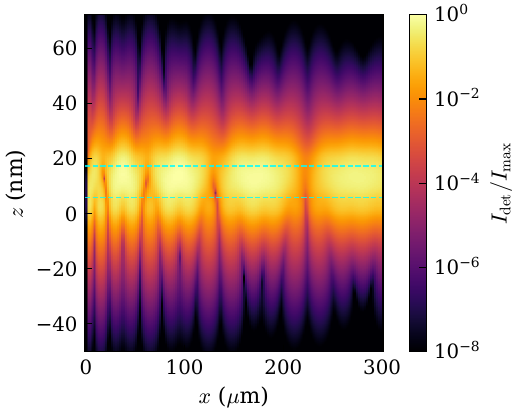}\label{fig:setupA_Fe_xz}}
    \hfill
    \subfloat[]{\includegraphics[width=0.32\textwidth]{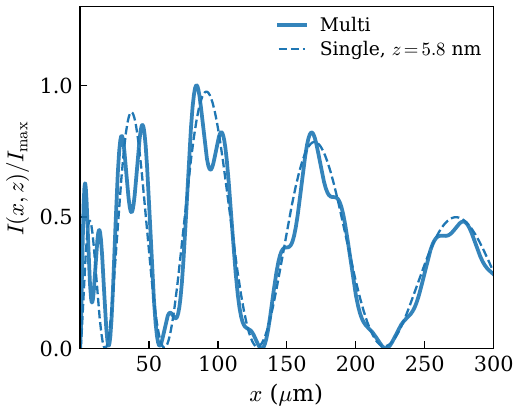}\label{fig:setupA_Fe_cut}}
    \caption{Multi-mode effects in Setup A with asymmetric Fe thickness. (a) Angle-integrated time spectrum for $L=0.1$ mm, decomposed into the contributions of the individual modes (blue and orange). The dashed line is the full multi-mode result. (b) Intensity $I(x,z)$ at a fixed delay time as a function of the propagation coordinate $x$ and the transverse position $z$. The turquoise lines mark the centers of the resonant layers. (c) Intensity along $x$ at the center of the lower Fe layer for the full multi-mode simulation (solid) and for mode 1 only (dotted).}
    \label{fig:setupA_Fe}
\end{figure*}
At a given propagation distance $x$, the relative phase $\Delta\phi$ between the two modes is frozen at a single value. The temporal response is then dominated by the well-known dynamical beat of nuclear forward scattering, which follows from the Bessel-function solution for a single mode [cf. Eq.~\eqref{eq:single_scattered}]. Multi-mode effects appear only as a modulation of the beat amplitude, such that individual beats are suppressed or slightly shifted. This makes them difficult to identify in the time spectrum alone.

At a fixed time $t$, the intensity $I(x,t)=|B(x,t)|^2$ as a function of the propagation coordinate $x$ directly reveals the phase evolution of the two-mode interference. Since $\Delta\phi(x)$ grows linearly with $x$, the field oscillates periodically between constructive and destructive interference with the spatial beat wavelength
\begin{equation}
    L_\text{beat} = \frac{\pi}{\delta q}.
    \label{eq:L_beat}
\end{equation}
For the present waveguide structures, $L_\text{beat}$ is in the $\mu$m range, much shorter than the full waveguide length. As a result, the spatially resolved intensity shows a rapid oscillation superimposed on the slower envelope of the dynamical beat, which makes multi-mode interference directly observable. While the time spectrum at fixed $x$ is sensitive to multi-mode effects only through amplitude modifications of individual beats, the spatially resolved intensity at fixed time captures the complete periodic interference structure. Scanning along the propagation direction is therefore a far more sensitive probe of multi-mode effects. We apply this method to the structure with different Fe thicknesses. The angle-integrated time spectrum in Fig.~\ref{fig:setupA_Fe_decomp} shows the full multi-mode result together with the single contributions of the two modes. The two modes follow different time courses and are shifted slightly against each other, such that the dips of mode 1 are partly filled by the mode 2. This reduces the depth of the minima in the full multi-mode spectrum. Since the guided-mode profiles are biorthonormal, the angle-integrated multi-mode spectrum is the sum of the two single-mode contributions (cf. Sec.~\ref{subsubsec:angleintegrated_flux}). The reduced dip depth results solely from the superposition of the two mode contributions. 

Next, we turn to the $x$- and $z$-resolved intensity, depicted in Fig.~\ref{fig:setupA_Fe_xz}. The intensity is highest inside the waveguide core and the turquoise lines mark the centers of the resonant layers. As expected for guided modes, part of the intensity also reach into the cladding in the form of evanescent tails. Compared to the intensity map of the symmetric waveguide (cf.\ Fig.~\ref{fig:intensity_xz_Setup_A}), we observe a modulation along the propagation axis that additionally varies along $z$. This is precisely the interference between the two modes discussed above, caused by their growing relative phase, which makes the multi-mode effect clearly visible. To compare the full intensity with the contribution of the dominant mode, we consider a cut along the $x$-axis at the center of the lower resonant layer in Fig.~\ref{fig:setupA_Fe_cut}. The interference is visible here as well.

%%%%%%%%%%%%%%%%%%%%%%%%%%%%%%%%%%%%%%%%%%%%%%%%%%%%%%%%%%%%
\begin{table*}[t]
  \caption{In-coupling coefficients $c_\lambda$ of the three-mode structures. Setup~D with $^{56}$Fe and $^{57}$Fe center layer has identical coefficients, since the electronic structure is the same.}
  \label{tab:results_2}
  \begin{ruledtabular}
  \begin{tabular}{lccc}
    Configuration & $c_1$ & $c_2$ & $c_3$ \\
    \hline
    Setup B
      & $6.0649 + 1.0756\times10^{-2} \mathrm{i}$
      & $7.2525\times10^{-7} - 1.5699\times10^{-7} \mathrm{i}$
      & $3.7375 + 2.0304\times10^{-1} \mathrm{i}$ \\
    Setup C
      & $6.2875 + 1.3202\times10^{-2} \mathrm{i}$
      & $-1.2460\times10^{-6} + 2.6818\times10^{-7} \mathrm{i}$
      & $3.5418 + 1.4401\times10^{-1} \mathrm{i}$ \\
    Setup D
      & $6.0372 + 1.2422\times10^{-2} \mathrm{i}$
      & $4.0263\times10^{-8} - 7.8933\times10^{-9} \mathrm{i}$
      & $3.8685 + 1.8069\times10^{-1} \mathrm{i}$ \\
  \end{tabular}
  \end{ruledtabular}
\end{table*}
\begin{figure*}[t]
    \centering
    \subfloat[]{\includegraphics[width=0.32\textwidth]{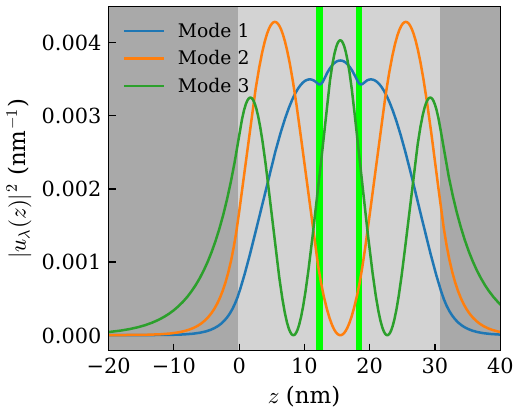}\label{fig:setupB_guided}}
    \hfill
    \subfloat[]{
        \includegraphics[width=0.32\textwidth]{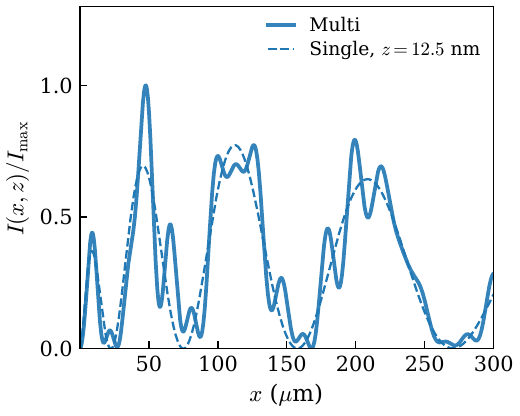}\label{fig:setupB_int_xz}}
    \hfill
    \subfloat[]{
        \includegraphics[width=0.32\textwidth]{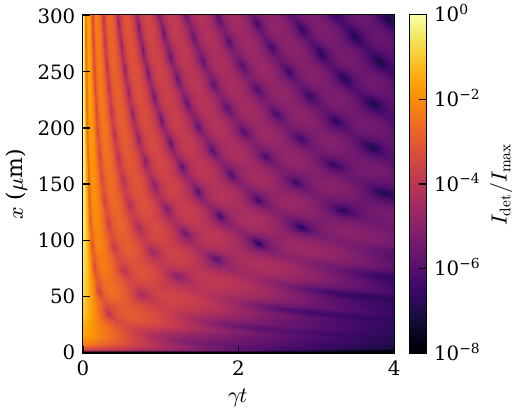}\label{fig:setupB_int_t_x}}

    \caption{(a) Guided-mode profiles of Setup B with three modes and two layers. Modes 1 and 3 are symmetric, whereas mode 2 is antisymmetric and has a node at the center, between the Fe layers. (b) Spatially resolved intensity of Setup B. Intensity along $x$ at a fixed time at the center of the lower Fe layer for the full multi-mode simulation (solid) and mode 1 only (dotted). (c) Intensity $I_{\rm det}(\gamma t,x)$ as a function of the time $\gamma t$ and the propagation length $x$.}
    \label{fig:setupB_xz}
\end{figure*}
%%%%%%%%%%%%%%%%%%%%%%%%%%%%%%%%%%%%%%%%%%%%%%%%%%%%%%%%%%%%%%

%%%%%%%%%%%%%%%%%%%%%%%%%%%%%%%%%%%%%%%%%%%%%%%%%%%%%%%%%%%%%%%%%%%%%%%%%%%%%%%
\subsection{Setup B: Three modes, two layers}
\label{subsec:setupB}
%%%%%%%%%%%%%%%%%%%%%%%%%%%%%%%%%%%%%%%%%%%%%%%%%%%%%%%%%%%%%%%%%%%%%%%%%%%%%%%

To study two modes with similar magnitude, we widen the waveguide such that it hosts a third mode. The structure is listed in Tab.~\ref{tab:setups} and the profile of the guided modes is plotted in Fig.~\ref{fig:setupB_guided}. The third mode is symmetric like mode 1 and has a comparable in-coupling coefficient (Tab.~\ref{tab:results_2}). Since both mode 1 and mode 3 are driven significantly, we expect features similar to those of the previous Section, where the asymmetry led to a measurable contribution of the second mode. However, these features should be more pronounced here.

We start with the spatially resolved intensity, Fig.~\ref{fig:setupB_int_xz}, which exhibits a clear interference modulation on top of the single-mode contribution of mode 1. The plot depends on the $z$-position and is evaluated here at the center of the lower Fe layer. The spatially resolved intensity is again a better observable to search for multi-mode effects comapred to the time spectrum. Since it depends only on the propagation constants, such a measurement also provides direct access to these internal quantities of the structure and allows one to check whether the guided modes have the expected propagation constants. Going a step further towards tailored nanostructures, the spatially resolved intensity is an important cross-check and an adjustable control parameter for tailored internal dynamics, e.g. a position-dependent collapse and revival feature or pulse shaping.

In the context of tailoring the internal mode dynamics, it is also interesting to study the intensity of the scattered field as a function of both the propagation coordinate $x$ and the time. Fig.~\ref{fig:setupB_int_t_x} visualizes such a map which is more complex than the corresponding maps for the single-layer case discsussed in Ref.~\cite{andrejic2024waveguide}. The curved shapes resulting from the dominant mode~1 are still visible, but the intensity is modulated along these curves in the form of very localized regions of low intensity. In the single-layer setup of Ref.~\cite{andrejic2024waveguide}, the interference of the scattered field appears as approximately horizontal minima, which disrupt the dynamical beat of the symmetric mode and affect both the temporal and the spatial response. In Fig.~\ref{fig:setupB_int_t_x} the minima are not horizontal. Instead, they follow a clear slope that appears approximately constant. This feature deserves a more detailed analysis of the internal mode dynamics in the future, since it indicates a degree of freedom: the intensity variation is not fixed along the time axis but can be manipulated in both the $x$- and $t$-coordinate.

%%%%%%%%%%%%%%%%%%%%%%%%%%%%%%%%%%%%%%%%%%%%%%%%%%%%%%%%%%%%%%%%%%%%%%%%%%%%%%%%
\begin{figure*}[t]
    \centering
    \includegraphics[width=\textwidth]{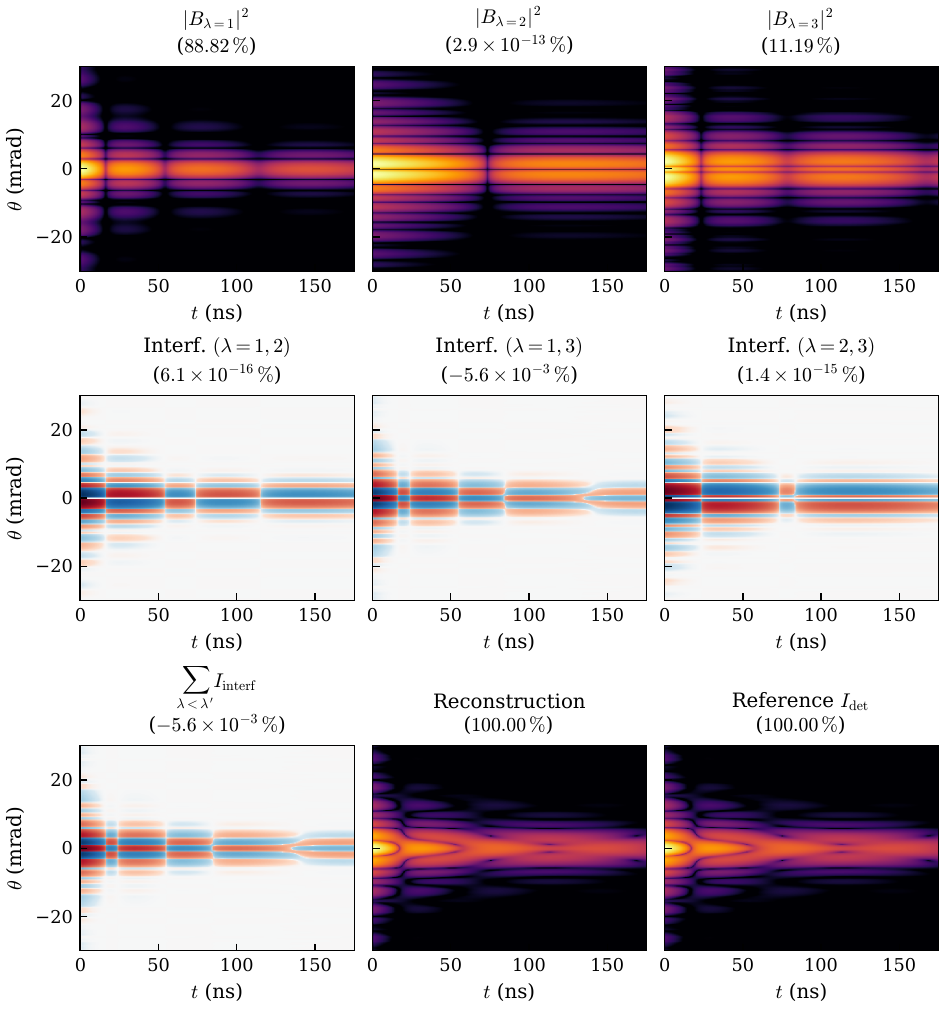}
    \caption{Mode decomposition of the angle- and time-resolved intensity of Setup B. Top row: pure contributions $I_\lambda(\theta,t)$ of modes 1-3. Middle row: pairwise interference terms $I_{\lambda\lambda'}(\theta,t)$ (red: constructive, blue: destructive). Bottom row: sum of all interference terms, reconstruction from all panels and full multi-mode simulation. Each panel is normalized to its own maximum, the numbers in the panel titles are the weights $w_X$ of Eq.~\eqref{eq:weights}.}
    \label{fig:setupB_decomp}
\end{figure*}

%%%%%%%%%%%%%%%%%%%%%%%%%%%%%%%%%%%%%%%%%%%%%%%%%%%%%%%%%%%%%%%%%%%%%%%%%%%%%%%

In the last part of the study of Setup B, we examine the far-field fringes given in Fig.~\ref{fig:setupB_decomp}. The top row shows the far-field propagation of the single-mode contributions $I_\lambda(\theta,t)$. Every panel is normalized to its own maximum for visibility, so the weights $w_X$ of Eq.~\eqref{eq:weights} are given in the panel titles. Because of the mode profiles, all three modes show a pronounced main maximum centered at $\theta=0$. Due to the nodes of mode 2 and mode 3, we find a very sharp minimum at $\theta=0$ (mode 2) and at $\theta\approx\pm1$ mrad (mode 3). Along the time axis, the intensity decays and the side maxima have lower intensity. Mode 1 is clearly dominant with a weight of approximately $89 \%$, mode 2 is very weak and mode 3 contributes approximately $11 \%$.

%%%%%%%%%%%%%%%%%%%%%%%%%%%%%%%%%%%%%%%%%%%%%%%%%%%%%%%%%%%%%%%%%%%%%%%%%%%%%%%
\begin{figure*}[t]
    \centering
    \subfloat[]{ \includegraphics[width=0.32\textwidth]{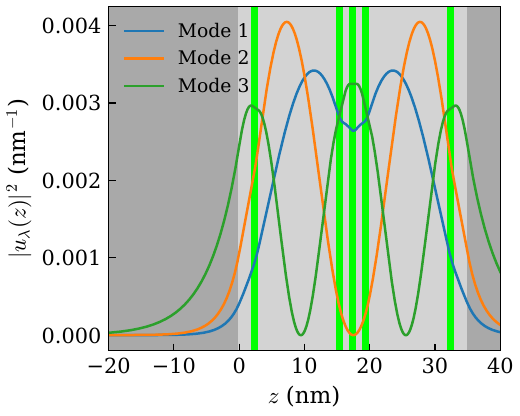}\label{fig:setupC_modes}}
    \hfill
    \subfloat[]{\includegraphics[width=0.32\textwidth]{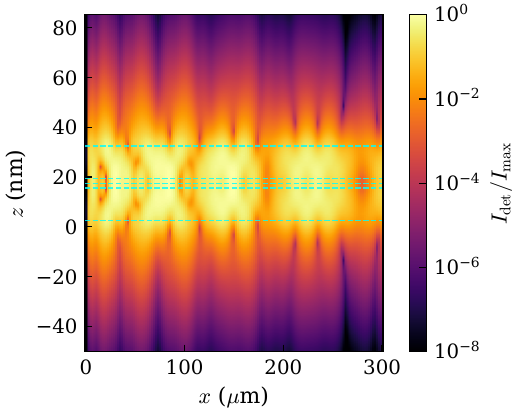}\label{fig:setupC_xz}}
    \hfill
    \subfloat[]{
    \includegraphics[width=0.32\textwidth]{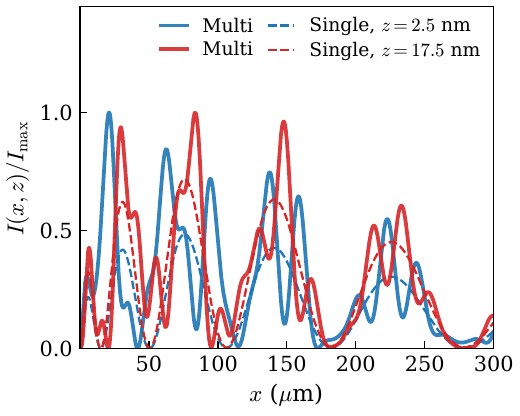}\label{fig:setupC_int_xz}}
    \caption{(a) Guided-mode profile of setup C hosting three modes and five layers. (b) Intensity distribution $I(x,z)$ at a fixed time with the layer positions marked in turquoise. (c) Intensity along $x$ at the position of an outer Fe layer ($z=2.5$ nm in blue) and of the central Fe layer ($z=17.5$ nm in red) for the full multi-mode simulation (solid) and mode 1 only (dotted).}
    \label{fig:setupC}
\end{figure*}

%%%%%%%%%%%%%%%%%%%%%%%%%%%%%%%%%%%%%%%%%%%%%%%%%%%%%%%%%%%%%%%%%%%%%%%%%%%%%%%
The second row of Fig.~\ref{fig:setupB_decomp} shows the interference terms $I_{\lambda\lambda'}$ for all mode pairs. Constructive interference (positive values) is shown in red and destructive interference (negative values) in blue, so that the corresponding weights can be positive or negative. The interference effect is rather small here and only the combination of modes 1 and 3 is relevant. The last row shows the sum of all interference terms, the reconstruction from all panels according to Eq.~\eqref{eq:angle_mode_decomp} and the full multi-mode simulation for comparison. The last two panels must agree up to numerical errors. This analysis allows us to understand the appearance of the far-field fringes, in particular the transition discussed above from the multi-mode case with its time-dependent features to the single-mode case with its block structure.

%%%%%%%%%%%%%%%%%%%%%%%%%%%%%%%%%%%%%%%%%%%%%%%%%%%%%%%%%%%%%%%%%%%%%%%%%%%%%%%
\subsection{Setup C: Three modes, five layers}
\label{subsec:setupC}
%%%%%%%%%%%%%%%%%%%%%%%%%%%%%%%%%%%%%%%%%%%%%%%%%%%%%%%%%%%%%%%%%%%%%%%%%%%%%%%
Next, we investigate a waveguide with three modes and five resonant layers, see structure parameters given in Tab.~\ref{tab:setups}. The guided-mode profiles are shown in Fig.~\ref{fig:setupC_modes} and the in-coupling coefficients are listed in Tab.~\ref{tab:results_2}. The resonant layers are arranged symmetrically. The three center layers are located at the central maximum of the third mode, while the two outer layers sit at the outer maxima of its profile. This arrangement leads to a stronger contribution of mode 3 than in the two-layer case, although the in-coupling coefficient almost does not change. Since the layers have a larger overlap with mode 3, the light-nucleus coupling is enhanced for this mode.

The stronger influence of mode 3 is apparent in the mode decomposition of the far field. Here, mode 3 contributes approximately $14.8 \%$ and the interference term with mode 1 approximately $0.2 \%$, which leads to a rather complex pattern for short waveguides. At a length of $0.8$ mm, we again obtain a very clear block structure that is produced solely by mode 1. 

Furthermore, this structure reveals a coupling between the layers that is mediated by their common mode 3. We investigate the spatially resolved intensity, whose $x$-$z$ map shows a pronounced spatial structure, plotted in Fig.~\ref{fig:setupC_xz}. This becomes even clearer in two cuts along the propagation axis at the position of an outer Fe layer ($z=2.5$ nm) and of the central Fe layer ($z=17.5$ nm), given in Fig.~\ref{fig:setupC_int_xz}. We observe an intensity oscillation between the two positions, recognizable by the alternating maxima of the solid blue and red curves. The minima of one curve approximately coincide with the maxima of the other, which indicates a transfer of intensity between the layers mediated by mode 3. This is consistent with a beating of modes 1 and 3, whose relative sign differs between the center and the outer positions. In the single-mode simulation, by contrast, no such shift occurs and the maxima of the dotted lines are aligned.

%%%%%%%%%%%%%%%%%%%%%%%%%%%%%%%%%%%%%%%%%%%%%%%%%%%%%%%%%%%%%%%%%%%%%%%%%%%%%%%
\subsection{Setup D: Quantum optical dark state}
\label{subsec:setupD}
%%%%%%%%%%%%%%%%%%%%%%%%%%%%%%%%%%%%%%%%%%%%%%%%%%%%%%%%%%%%%%%%%%%%%%%%%%%%%%%
\begin{figure}[b]
    \centering
    \includegraphics[width=8.2cm]{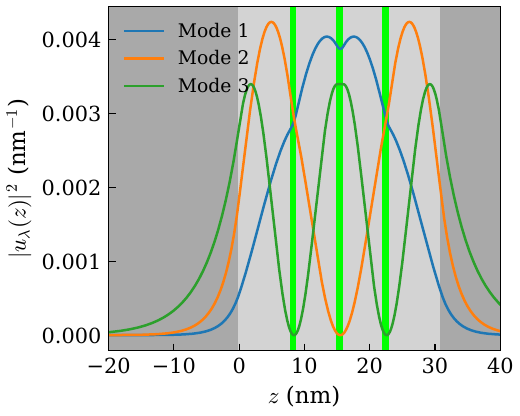} 
    \caption{Guided-mode profiles of Setup D with three modes and three layers. The two outer Fe layers are located at the nodes of mode 3. Replacing the center layer by $^{56}$Fe leaves the electronic structure and thus the mode profiles unchanged.}
    \label{fig:modes_setupD}
\end{figure}
%%%%%%%%%%%%%%%%%%%%%%%%%%%%%%%%%%%%%%%%%%%%%%%%%%%%%%%%%%%%%%%%%%%%%%%%%%%%%%%
The case $N_L<N_\Lambda$ offers a feature that is absent for $N_L\geq N_\Lambda$. Since the highest guided mode has $N_\Lambda-1$ nodes, all resonant layers can be placed at the nodes of this mode. This leads to the formation of a dark mode, as we discuss in this Section. 

If $u_\lambda(z_j)=0$ at all resonant layers $j$, then row and column $\lambda$ of $K$ vanish (cf. Eq.~\eqref{eq:Gamma}). The equation of motion for $a_\lambda$ then decouples and yields $a_\lambda=0$ and therefore $\beta_\lambda(x,\omega)=c_\lambda(x)$. Mode $\lambda$ propagates freely and independently of $\omega$, as if no nuclei were present.

%%%%%%%%%%%%%%%%%%%%%%%%%%%%%%%%%%%%%%%%%%%%%%%%%%%%%%%%%%%%%%%%%%%%%%%%%%%%%%%%
\begin{figure*}[t]
    \centering
    \subfloat[]{\includegraphics[width=0.45\textwidth]{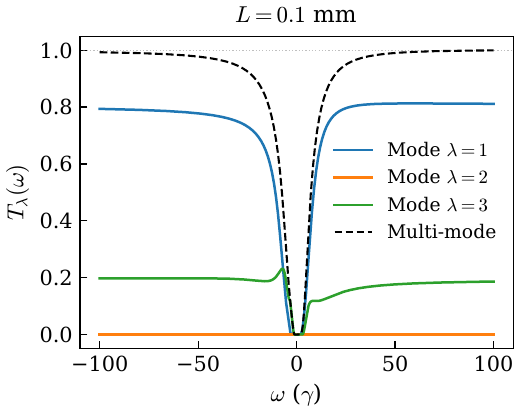}\label{fig:setupD_T3}}
        \hfill
    \subfloat[]{
        \includegraphics[width=0.45\textwidth]{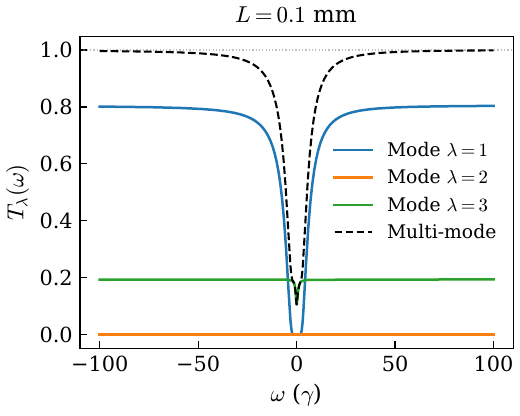}\label{fig:setupD_T2}}
    \vspace{0.5cm}
    \subfloat[]{\includegraphics[width=0.45\textwidth]{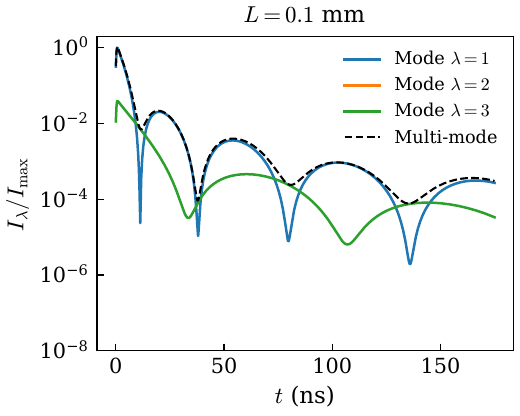}\label{fig:setupD_t3}}
    \hfill
    \subfloat[]{\includegraphics[width=0.45\textwidth]{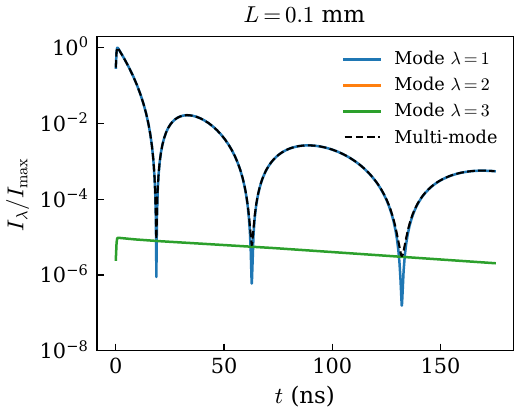}\label{fig:setupD_t2}}
    \caption{Dark-mode Setup D for $L=0.1$ mm. (a, b) Transmission spectra decomposed into the contributions of the three guided modes, the dashed line is the full transmission. (c, d) Corresponding angle-integrated time spectra. Panels (a, c) show the structure with three $^{57}$Fe layers and (b, d) the structure with the $^{56}$Fe center layer.}
    \label{fig:setupD_dark}
\end{figure*}
%%%%%%%%%%%%%%%%%%%%%%%%%%%%%%%%%%%%%%%%%%%%%%%%%%%%%%%%%%%%%%%%%%%%%%%%%%%%%%%%

To study this, we consider a three-layer waveguide with the structure listed in Tab.~\ref{tab:setups}. By replacing the center $^{57}$Fe layer with $^{56}$Fe, we obtain almost the same electronic structure and therefore identical mode profiles. However, $^{56}$Fe has no nuclear resonance at this transition energy, which allows us to switch off the nuclear interaction for this layer. The structure hosts three guided modes, of which only modes 1 and 3 are actively excited because of symmetry. The in-coupling coefficients are listed in Tab.~\ref{tab:results_2}. Since they only depend on the mode profiles, they are identical for both  $^{57}$Fe and $^{56}$Fe center layer configurations. The mode profile is depicted in Fig.~\ref{fig:modes_setupD}. For the replaced center layer, both remaining $^{57}$Fe layers are located at the nodes of mode 3, which provides the basis for a dark mode. The full three-layer structure (with all three layers $^{57}$Fe) serves as a reference and shows that the dark mode disappears as soon as the resonant nuclei are  exposed also to mode 3 via the middle layer.

Figure~\ref{fig:setupD_T3} and \ref{fig:setupD_T2} depict the transmission spectra for the two configurations and Fig.~\ref{fig:setupD_t3} and ~\ref{fig:setupD_t2} the corresponding time spectra. In the transmission plots, the dashed line shows the full transmission and the colored lines show the contributions of the three guided modes according to Eq.~\eqref{eq:transmission_mode}. As expected from the negligible in-coupling coefficient $c_2$, mode 2 vanishes. Mode~1 is dominant and shows the typical transmission dip close to the resonance, resembling the one measured in Ref.~\cite{lohse2026interferometric}. In both configurations, the contribution of mode 1 drops to zero transmission on resonance. The role of the dark mode becomes visible in the contribution of mode 3 (green). For the three-$^{57}$Fe-layer structure, the contribution of mode 3 saturates at approximately $T=0.2$ far from the resonance and shows a feature that resembles a Fano profile. For detunings very close to zero, the transmission drops to zero, whereas for larger detunings it rises and saturates again at $T=0.2$.

In contrast, the contribution of mode 3 is almost constant over the entire frequency range in Fig.~\ref{fig:setupD_T2} , where the center layer is replaced by $^{56}$Fe. We observe the freely propagating mode 3, whose transmission depends only on its in-coupling coefficient. Since this mode is not exposed to the resonant layers, no light-nucleus coupling takes place and the mode defined by the electronic structure of the waveguide propagates through the sample. Hence, for a perfect dark mode, the transmission minimum is lifted from zero to the frequency-independent free-field contribution of this mode. The small dip close to the resonance shows that the transmission is very sensitive to perturbations and that the dark mode is not perfectly realized because there is a small residual light-nucleus coupling. There are two reasons for this feature: First, the positioning of the layers at exactly the nodes is difficult and there is a non-vanishing, remaining  mode value. The second reason is the non-zero thickness of the resonant layers. For a layer of thickness $d$ centered on a node, the overlap of mode and layers does not vanish. For $\delta$-like layers, we therefore expect a more robust dark mode.

This discussion shows that a more detailed study of the frequency dependence is required, e.g. to understand the Fano-like features. It is also a first step towards tailored nanostructures in which the transmission minimum is shifted to a preferred transmission level or the narrow spectral feature is placed at a desired frequency, which could act as a probe in the hard x-ray regime.

To further elucidate the sensitivity of the transmission, we compare the time spectra of the two structures provided in Fig.~\ref{fig:setupD_t3} and ~\ref{fig:setupD_t2}. The three-$^{57}$Fe-layer structure shows a typical multi-mode time spectrum. Compared to the single-mode result for mode 1 (blue), the full multi-mode spectrum (dashed) has less pronounced dips, since they are filled by the contribution of mode 3 (green). Both single-mode contributions show a Bessel-function pattern. This is different for the $^{56}$Fe configuration. While mode 1 still exhibits a Bessel pattern, the contribution of mode 3 is smooth and decays exponentially, i.e. it is a straight line due to the logarithmic plot. The slope is close to the single-nucleus decay in the optically thin limit. Hence, mode 3 is only weakly collective. Its time spectrum is well described by a single exponential, but with a decay rate enhanced by about $15\%$ relative to the natural linewidth. The dynamical beat, the oscillations of the Bessel function, only sets in when the argument $\sqrt{\gamma\xi_{\rm eff,3}t}$ reaches the first zero of $J_1$. The effective optical depth of mode 3 therefore remains too small to resolve any oscillation and the residual coupling shows up only as a slightly faster exponential decay and produces a visible dip in $T(\omega)$.
  
%%%%%%%%%%%%%%%%%%%%%%%%%%%%%%%%%%%%%%%%%%%%%%%%%%%%%%%%%%%%%%%%%%%%%%%%%%%%%%%%%%%%%%%%%%%%%%%%%%%%%%%%%%%%%%%
\section{Conclusion \& Outlook}
\label{sec:fin}
%%%%%%%%%%%%%%%%%%%%%%%%%%%%%%%%%%%%%%%%%%%%%%%%%%%%%%%%%%%%%%%%%%%%%%%%%%%%%%%%%%%%%%%%%%%%%%%%%%%%%%%%%%%%%%%
We have developed a formalism for x-ray waveguides in the front-coupling geometry for an arbitrary number $N_L$ of resonant Mössbauer layers coupled to several guided modes ($N_\Lambda$). Starting from the operator-valued equation of motion of the magnetic field based on the dyadic Green's function, we have derived a Volterra integral equation for the field. The rank-one structure in the layer indices reduces the memory kernel to an $N_\Lambda$-dimensional problem, which turns the integral equation into a first-order differential equation. This equation is solved using the van Loan's method. Finite layer thicknesses are included by Gauss-Legendre quadrature. From the solution we have constructed experimentally accessible observables, namely the angle-integrated and angle-resolved time spectra, the transmission spectrum and the spatially resolved intensity, together with an exact decomposition of the angle- and time-resolved signal into single-mode and interference contributions.

Applied to four exemplary structures, the formalism renders the origin of the observed features directly accessible. Breaking the symmetry of a two-layer, two-mode waveguide makes the otherwise antisymmetric mode contribute and replaces the separable angle-time pattern by time-dependent, curved fringes. In the time spectrum, multi-mode effects appear only as small shifts and partly filled dips, whereas the intensity as a function of the propagation coordinate at fixed delay time shows the spatial beating of the modes, giving access to their propagation constants. In the three-mode structures, the interference between modes is resolved in the far-field and is quantified by the weights of the mode decomposition. For five layers, we find an intensity transfer between layers mediated by a common mode. Eventually, by placing all resonant layers at the nodes of a mode, we obtain a quantum optical dark state for $N_L<N_\Lambda$.  The residual dip in the transmission shows that this observable is a more sensitive probe of the layer positioning and thickness than the time spectrum. 

Several directions follow from this work. The intensity map of Setup B shows minima that follow a sloped line in the $(x,t)$ plane. This suggests that the intensity can be shaped in the propagation coordinate and the delay time independently and it calls for an analytical description of the internal mode dynamics, for example through the eigenvalues of $H(\omega)$ using a Laplace approach. The Fano-like profile of the third mode in Setup D, and the sensitivity of the dark state to the layer thickness and position, motivate a systematic study of the frequency dependence as well. The matrix $H(\omega)$ is non-Hermitian, so the multilayer structures are natural candidates for engineering non-Hermitian and topological models, in analogy to the multilayer realizations in x-ray cavities.  Further extensions include the hyperfine structure by applying external magnetic fields and the nonlinear regime at narrow-band XFEL sources. In the latter case the operator equation for the field remains valid, but the linear susceptibility has to be replaced by the full Maxwell-Bloch equations.

%%%%%%%%%%%%%%%%%%%%%%%%%%%%%%%%%%%%%%%%%%%%%%%%%%%%%%%%%%%%%%%%%%
%%%%%%%%%%%%%%%%%%%%%%%%%%%%%%%%%%%%%%%%%%%%%%%%%%%%%%%%%%%%%%%%%%%
\acknowledgments
%%%%%%%%%%%%%%%%%%%%%%%%%%%%%%%%%%%%%%%%%%%%%%%%%%%%%%%%%%%%%%%%%%%
This work was supported by
the German Science Foundation (Deutsche Forschungsgemeinschaft, DFG) in
the framework of the Cluster of Excellence on Complexity,  Topology and Dynamics
in Quantum Matter ct.qmat (EXC 2147, Project No.
390858490). This work was also funded by dtec.bw – Digitalization and Technology Research Center of the Bundeswehr. dtec.bw is funded by the European Union – NextGenerationEU.
AP gratefully acknowledges the Heisenberg Program of the
DFG  (Project No.~435041839). 
%%%%%%%%%%%%%%%%%%%%%%%%%%%%%%%%%%%%%%%%%%%%%%%%%%%%%%%%%%%%

\clearpage
\onecolumngrid
\appendix
\section{Separability of the angle- and time-resolved signal}
\label{app:separability}
In general, Eq.~\eqref{eq:I_det_angle_time} is not separable into the product of an angular and a temporal factor. This follows directly from the mode representation of the exit-face field. With the angular mode profiles $\tilde u_\lambda(\theta)$, Eq.~\eqref{eq:u_tilde}, and the time-dependent mode amplitudes
\begin{align}
  b_\lambda(L,t)=\int\frac{\dd\omega}{2\pi}  \big[\beta_\lambda(L,\omega)-c_\lambda(L,\omega)\big]e^{-i\omega t},
\end{align}
Eq.~\eqref{eq:I_det_angle_time} becomes (with $|\bm e|=1$)
\begin{align}
  I_{\rm ang}(\theta,t)=\Big|\sum_{\lambda}\tilde u_\lambda(\theta) b_\lambda(L,t)\Big|^2 .
  \label{eq:I_ang_modes}
\end{align}
The angular profiles $\tilde u_\lambda(\theta)$ are fixed by the waveguide geometry and the entire delay-time dependence resides in $b_\lambda(L,t)$ which already contain the mode mixing through the off-diagonal elements of $K$. Writing $\tilde u_\lambda(\theta)=|\tilde u_\lambda(\theta)|e^{i\varphi_\lambda(\theta)}$ and $b_\lambda(L,t)=|b_\lambda(L,t)|e^{i\psi_\lambda(t)}$, the terms of Eq.~\eqref{eq:angle_mode_decomp} read
\begin{align}
  I_{\rm ang}^{(\lambda)}(\theta,t)&=|\tilde u_\lambda(\theta)|^2 |b_\lambda(L,t)|^2,\\
  I_{\rm ang}^{(\lambda\lambda')}(\theta,t)&=2 |\tilde u_\lambda(\theta)| |\tilde u_{\lambda'}(\theta)| |b_\lambda(L,t)| |b_{\lambda'}(L,t)|  \cos\!\big(\Delta\varphi_{\lambda\lambda'}(\theta)+\Delta\psi_{\lambda\lambda'}(t)\big),
  \label{eq:I_ang_cross}
\end{align}
with the phase differences $\Delta\varphi_{\lambda\lambda'}=\varphi_\lambda-\varphi_{\lambda'}$ and $\Delta\psi_{\lambda\lambda'}=\psi_\lambda-\psi_{\lambda'}$.

Each pure term is by construction a product of an angular and a temporal factor and thus has a box-like structure in the $(\theta,t)$ plane. The interference terms have a separable amplitude as well, but their sign is set by the cosine, whose argument mixes $\theta$ and $t$. Its fringes follow the contours of constant total phase $\Delta\varphi_{\lambda\lambda'}(\theta)+\Delta\psi_{\lambda\lambda'}(t)$. If the relative phase $\Delta\psi_{\lambda\lambda'}$ does not depend on $t$, the fringes stay at fixed angles and are only modulated in amplitude by $|b_\lambda||b_{\lambda'}|$. A time-dependent relative phase, in contrast, shifts the fringes with the delay time and makes the interference pattern curved in the $(\theta,t)$ plane.

Condition for factorization:
Eq.~\eqref{eq:I_ang_modes} factorizes if all contributing modes share the same temporal dependence up to a constant complex factor,
\begin{align}
  b_\lambda(L,t)=\kappa_\lambda  g(t)\qquad \forall \lambda,
  \label{eq:same_time_dep}
\end{align}
with $t$-independent $\kappa_\lambda\in\mathbb C$. Then
\begin{align}
  I_{\rm ang}(\theta,t)=|\tilde u_{\rm eff}(\theta)|^2 |g(t)|^2, \qquad   \tilde u_{\rm eff}(\theta)=\sum_\lambda\kappa_\lambda \tilde u_\lambda(\theta).
\end{align}
This holds in particular if only a single mode contributes. Modes that are not coupled to the nuclei (dark modes) have $b_\lambda=0$ and do not enter. Conversely, if Eq.~\eqref{eq:same_time_dep} is violated, the ratio $b_\lambda/b_{\lambda'}$ depends on $t$ and the cross terms of Eq.~\eqref{eq:I_ang_cross} give the pattern a time-dependent angular structure.

Negligible mode mixing:
For negligible mixing, i.e. $K$ effectively diagonal, each mode follows the single-mode solution [cf. Eq.~\eqref{eq:single_scattered}] with its own effective optical depth $\xi_{{\rm eff},\lambda}=\xi K_{\lambda\lambda}L$. After subtraction of the free field the $\delta(t)$ term drops out and
\begin{align}
  b_\lambda(L,t)=c_\lambda e^{iq_\lambda L} s(t\xi_{{\rm eff},\lambda}),\qquad s(t\xi_{\rm eff})=-\Theta(t) e^{-\gamma t/2} 
  \frac{\sqrt{\gamma\xi_{\rm eff}}}{2\sqrt t} J_1\!\big(\sqrt{\gamma\xi_{\rm eff} t}\big).
\end{align}
The prefactor $c_\lambda e^{iq_\lambda L}$ is time-independent and plays the role of $\kappa_\lambda$. Eq.~\eqref{eq:same_time_dep} therefore holds if the effective optical depths coincide, $\xi_{{\rm eff},\lambda}=\xi_{{\rm eff},\lambda'}$, since the position of the zeros of the Bessel function, i.e. the dynamical beats, is set by $\xi_{\rm eff}$. Different $K_{\lambda\lambda}$ and mode mixing through the off-diagonal elements of $K$, make the dynamical beats of the modes differ. The relative amplitude and phase of the modes then change with $t$, which produces the time-dependent angular structure.

\clearpage
 
\twocolumngrid
\bibliography{ref}
\end{document}